\pdfoutput=1
\documentclass[aps,prl,reprint,floatfix,superscriptaddress,longbibliography]{revtex4-2}
\usepackage{amsmath,amssymb,mathtools,graphicx,bm,booktabs,array}
\usepackage{placeins}
\usepackage{xcolor}
\usepackage[colorlinks=true,citecolor=blue,linkcolor=blue,urlcolor=blue]{hyperref}
\hypersetup{pdftitle={Multipartite Islands and the Handover of an Infalling Diary},pdfauthor={Debarshi Basu, Qiang Wen and Mingshuai Xu}}
\newcommand{\dd}{\mathrm d}
\newcommand{\ext}{\operatorname*{ext}}

\newcommand{\Dq}{\Delta_{\mathrm{QES}}}

\newcommand{\Pprod}{\mathcal P_{\rm prod}}
\newcommand{\GM}{GM^{(3)}}
\newcommand{\GMc}{GM^{(3)}}

\begin{document}
\title{Multipartite Islands and the Handover of an Infalling Diary}
\author{Debarshi Basu}
\email[Contact author: ]{debarshi.128@gmail.com}
\affiliation{School of Physics and Shing-Tung Yau Center, Southeast University, Nanjing 210096, China}
\author{Qiang Wen}
\email[Contact author: ]{wenqiang@seu.edu.cn}
\affiliation{School of Physics and Shing-Tung Yau Center, Southeast University, Nanjing 210096, China}
\author{Mingshuai Xu}
\email[Contact author: ]{xumingshuai@seu.edu.cn}
\affiliation{School of Physics and Shing-Tung Yau Center, Southeast University, Nanjing 210096, China}

\begin{abstract}
When does an infalling diary leave an old black hole's share of the interior? We propose an island formula for multi-entropy that partitions the interior among the black hole, recent and early radiation. In Jackiw--Teitelboim gravity, a pure diary in vacuum remains in the black hole's multipartite island until the horizon entropy returns to its pre-infall value. For a small diary this takes $1+r$ times the decoding delay, where $r=2$ is the ratio of radiated to lost entropy. At this handover the genuine multi-entropy and the Markov gap change slope; the three parties' entropies stay smooth.
\end{abstract}
\maketitle

A diary thrown into an old black hole can be decoded from the Hawking radiation after a delay~\cite{HaydenPreskill2007,Penington:2019npb}. The island formula~\cite{Penington:2019npb,Almheiri:2019psf,AMMZ2019,Almheiri:2019qdq,Penington:2019kki,AHMST2021} reproduces the Page curve~\cite{Page1993avg,Page:1993wv,HLW2006} and says when the radiation can decode the diary. It does not say which part of the system holds the diary meanwhile~\cite{HKL2020,Waghmare2026}. We find that a pure diary in vacuum remains in the black hole's multipartite island even after decoding becomes possible. For a small diary in vacuum, the handover comes three decoding delays after infall. Two three-party quantities change slope at that moment, while the entropies of the three parties do not.

Let $A$ denote the black hole and its near zone, $B$ the radiation emitted during a time window, and $C$ the earlier radiation together with all purifiers~\cite{HaydenPreskill2007}. The decoding criterion treats the radiation $BC$ as a whole. Can correlations among all three parties reveal how long the diary remains in $A$'s share of the interior after $BC$ can decode it?

Multi-entropy treats all three parties symmetrically~\cite{Gadde:2022cqi,Gadde:2023zzj}. Its genuine part,
\begin{equation}
 \GM=S^{(3)}-\tfrac12(S_A+S_B+S_C),
\end{equation}
vanishes for a product of bipartite pairs~\cite{IizukaNishida:2025genuine}. Random-state models predict that $\GM$ rises and falls during evaporation~\cite{Iizuka:2024bhmulti,IizukaNishida:2025genuine}. Its gravitational origin requires knowing how the three parties divide the black-hole interior, which their separate entanglement islands do not specify.

We propose a joint island prescription and apply it to an evaporating black hole in Jackiw--Teitelboim (JT) gravity. Whether $A$ and $C$ share an interface or leave room for $B$ between them sets the phases; assuming a replica-symmetric continuation, the multipartite transition precedes the ordinary island transition of $B$ when both occur. The shared interface also computes the reflected entropy of $A$ and $C$, so $\GM$ and the Markov gap~\cite{AkersRath2020,Wen2021BPE} record the same history.

\begin{figure}[!tb]
 \includegraphics[width=\columnwidth]{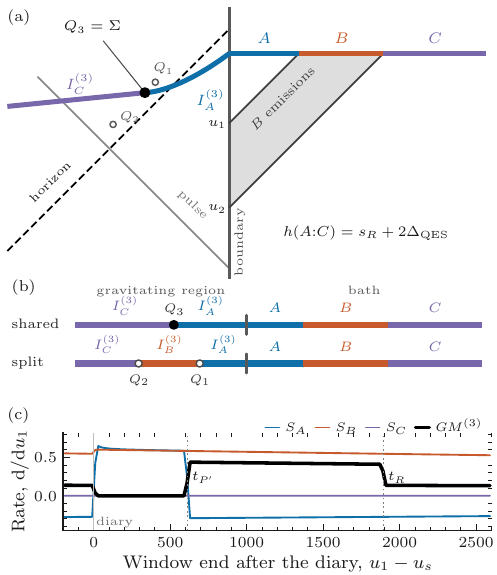}
 \caption{Two ways to divide the interior, and the diary signal. (a) The ordinary quantum extremal surfaces of $A$ and $C$ are $Q_1$ and $Q_2$. Their joint interface $Q_3$ coincides with the reflected-entropy cross-section $\Sigma$. (b) In the shared partition $I_B^{(3)}$ is empty. In the split partition $I_B^{(3)}$ extends from $Q_2$ to $Q_1$. (c) Rates of change with the window end for the diary of Fig.~\ref{fig:diary}(a), full JT entropies: at $t_R$ only $\GM$ changes rate, and with it the Markov gap $h(A{:}C)=2(\GM+\delta_{\rm J})$ (not shown).}
 \label{fig:junction}
\end{figure}

\paragraph{An island formula for multi-entropy.---}
For $q$ parties the replica construction uses $n^{q-1}$ copies labelled by $\mathbb Z_n^{q-1}$~\cite{Gadde:2022cqi,Gadde:2023zzj}. In terms of the sewn gravity--matter partition function,
\begin{equation}
 S_n^{(q)}=\frac{\log[\mathcal Z_n^{(q)}/\mathcal Z_1^{n^{q-1}}]}{n^{q-2}(1-n)},\qquad S^{(q)}=\lim_{n\to1}S_n^{(q)}.
 \label{eq:replica}
\end{equation}
Extend the replica label of each boundary party $A_k$ into a possibly empty region $I_k^{(q)}$, its \emph{multipartite island}, which need not coincide with its ordinary island $I_k$. Together these regions form a partition $\mathcal P$ of the gravitating region. In Einstein gravity we propose
\begin{align}
 \mathcal S_{\rm gen}^{(q)}[\mathcal P]
 &=\sum_\alpha\frac{\operatorname{Area}(\mathfrak a_\alpha)}{4G_{\rm ren}}
 +S_{\rm mat}^{(q)}(A_1\cup I_1^{(q)}{:}\cdots{:}A_q\cup I_q^{(q)}),\nonumber\\
 S^{(q)}&=\min_{\mathcal P}\ext_{\mathfrak a(\mathcal P)}\mathcal S_{\rm gen}^{(q)}[\mathcal P].
 \label{eq:island}
\end{align}
Each interface $\mathfrak a_\alpha$ contributes once. We extremize all interfaces together and compare the resulting entropies across partitions and matter channels. For $q=2$ this reduces to the ordinary island formula.

The local replica argument is the same at each smooth interface~\cite{Lewkowycz:2013nqa,Faulkner:2013ana,EngelhardtWall:2014qes}. For $\Gamma_n^{(q)}=-\log\mathcal Z_n^{(q)}$ the area and matter responses in a fixed sector give (Appendix A)
\begin{equation}
 \Gamma_n^{(q)}-n^{q-1}\Gamma_1
 =(n-1)n^{q-2}\mathcal S_{\rm gen}^{(q)}+O((n-1)^2).
 \label{eq:replicaexpansion}
\end{equation}
Stationarity fixes the local rule, not the dominant global partition.

For the three-party geometry we restrict the comparison to two partitions, ordered from the interior outward: shared ($C|A$) and split ($C|B|A$) [Fig.~\ref{fig:junction}(b)]. In both, $A$ occupies the outermost region because an interface at the boundary would cost a divergent dilaton. We assume a smooth replica-symmetric continuation near $n=1$~\cite{Gadde:2022cqi,HTT2024}, and that only orderings with no net twist compete: where the gravitating region meets the bath, the bath twists cancel every replica monodromy. These are the shared and split partitions; we take the island-free partition to be subdominant. Replica symmetry may break at integer $n>2$~\cite{SM,PWW2022}.

\paragraph{The shared surface.---}
We couple JT gravity through a transparent boundary to a flat bath containing a large-$c$ conformal field theory~\cite{AMMZ2019}. The right boundary system and $[0,b_1]$ form $A$, the interval $[b_1,b_2]$ forms $B$, and the rest belongs to $C$ [Fig.~\ref{fig:junction}(a)]. Write $S_{\rm mat}(Q,b_i)$ for the matter entropy between a bulk point $Q$ and a bath endpoint $b_i$. The ordinary generalized entropies are
\begin{equation}
 G_i(Q)=S_0+\phi(Q)+S_{\rm mat}(Q,b_i).
\end{equation}
Their selected quantum extremal surfaces (QESs) $Q_i$ give $g_i=G_i(Q_i)$. We focus on windows in which $A$ and $C$ have ordinary islands, so $S_A=g_1$ and $S_C=g_2$.

In the shared partition $I_B^{(3)}$ is empty, and a single point separates $I_C^{(3)}$ from $I_A^{(3)}$. The three twist operators at $Q,b_1,b_2$ have equal dimensions. Their three-point function gives the generalized multi-entropy of this partition~\cite{Gadde:2022cqi,IizukaNishida:2025genuine},
\begin{equation}
 \mathcal S_{\rm sh}^{(3)}(Q)=\tfrac12[G_1(Q)+G_2(Q)+S_{\rm mat}(B)]+s_3,
 \label{eq:identity}
\end{equation}
where $s_3=-\partial_n\log C_n^{(3)}|_{n=1}$ has holographic value $(c/4)\log(4/3)$. Here $S_{\rm mat}(B)$ is the entropy of the bath interval alone, before minimization over ordinary islands. The shared QES $Q_3$ extremizes $G_1+G_2$. Relative to choosing the two endpoints independently, the cost is
\begin{equation}
 \Dq=\tfrac12[G_1(Q_3)+G_2(Q_3)-g_1-g_2].
 \label{eq:delta}
\end{equation}
On the static slice $Q_3$ lies between the two ordinary minima and $\Dq\ge0$ (Appendix B). In a time-dependent geometry stationarity alone does not fix its sign, but in unperturbed evaporation $\Dq$ is half the entropy produced [Eq.~\eqref{eq:production}].

In the connected sector the reflected-entropy island rule~\cite{CMR2020,LCZ2020} gives
\begin{equation}
 S_R(A{:}C)=\ext_\Sigma[G_1(\Sigma)+G_2(\Sigma)]-S_{\rm mat}(B)+s_R,
 \label{eq:SRisland}
\end{equation}
where $s_R=(c/3)\log2$~\cite{DF2019}. Thus the cross-section $\Sigma$ is precisely $Q_3$. Two static calculations test the multipartite island formula~\eqref{eq:island} itself, not only this identification. Solved by conformal welding at first order in $n-1$, the gravitational replica equations place the interface at $Q_3$ (Appendix B). In a doubly holographic model, an extremal bulk web reproduces the shared endpoint of Eq.~\eqref{eq:island}, its phase order and, up to a constant per endpoint, its values; the $A{:}C$ cross-section ends at the same point (Appendix C)~\cite{BasuXu:2026bcft,SuzukiTakayanagi2022}.

Unlike $I(A{:}C)$, the reflected entropy need not be fixed by $S_A,S_B,S_C$. Their difference, the Markov gap $h=S_R-I$, vanishes for states assembled from bipartite pairs~\cite{AkersRath2020,HPS2021,Zou2021,LuLin2023}. While $S_B=S_{\rm mat}(B)$, subtracting $I(A{:}C)=g_1+g_2-S_{\rm mat}(B)$ from Eq.~\eqref{eq:SRisland} gives
\begin{align}
 h(A{:}C)&=s_R+2\Dq,\label{eq:markov}\\
 \GM_{\rm sh}&=s_3+\Dq=\tfrac12 h(A{:}C)-\delta_{\rm J},\label{eq:GM}
\end{align}
where the second line follows from Eq.~\eqref{eq:identity} and
\begin{equation}
 \delta_{\rm J}=s_R/2-s_3=(c/12)\log(27/16)
\end{equation}
is the saving at a $120^\circ$ Steiner vertex~\cite{Gadde:2022cqi,IMN2025}. Equation~\eqref{eq:GM} is the physical $\GM$ only where the shared partition dominates, which we determine next.

\paragraph{Two island transitions.---}
In the split partition $I_B^{(3)}$ extends from $Q_2$ to $Q_1$ [Fig.~\ref{fig:junction}(b)]. In the factorized matter channel, each interface pairs with its own bath endpoint. We normalize the conformal blocks to unity, so the split partition has multi-entropy $g_1+g_2$. The index-two matter calculation supports this channel but does not establish its continuation to $n=1$ (Appendix A).

Let $\widetilde I=g_1+g_2-S_{\rm mat}(B)$, so that
\begin{gather}
 S_B=\min\{S_{\rm mat}(B),g_1+g_2\},\\
 I(A{:}C)=\max(0,\widetilde I).
\end{gather}
Comparing the shared and split multi-entropies gives
\begin{equation}
 \GM=\min\bigl\{s_3+\Dq+\tfrac12[-\widetilde I]_+,\ \tfrac12[\widetilde I]_+\bigr\},
 \label{eq:phases}
\end{equation}
with $[x]_+=\max(0,x)$. For $\widetilde I>0$ this is $\min\{\tfrac12h(A{:}C)-\delta_{\rm J},\tfrac12 I(A{:}C)\}$. For $K=s_3+\Dq>0$ there are three phases. For $\widetilde I>2K$ the shared partition wins and $\GM=K$. For $0<\widetilde I<2K$ the split partition wins: $B$ has a multipartite island but no ordinary island, and $\GM=\widetilde I/2$. This saturates the holographic bounds~\cite{BKCMR2026,SM}
\begin{equation}
 \tfrac12h(A{:}B),\tfrac12h(B{:}C)\ge\GM.
\end{equation}
For $\widetilde I<0$, $B$ also has its ordinary island and $\GM$ vanishes at this order. Equation~\eqref{eq:markov} needs only the connected $AC$ wedge. In our windows this persists through the first transition and ends at the second.

\paragraph{Entropy fluxes and the history functional.---}
To locate the transitions we follow the JT joining model after a large pulse hits an initially extremal black hole~\cite{Almheiri:2019psf}. At bath time $t$, $B$ collects radiation emitted between $u_2=t-b_2$ and $u_1=t-b_1$, a window of length $L=u_1-u_2$. Outgoing modes are in the vacuum of Poincar\'e time $X=f(u)$; incoming modes are thermal at a constant temperature $T_b$, zero for vacuum, with purifiers in $C$~\cite{CFHMR2020}. With $S_{\rm BH}=S_0+2\pi\phi_rT$ and $T(0)=T_1$, energy balance gives
\begin{equation}
 \frac{\dd T^2}{\dd u}=\gamma(T_b^2-T^2),\qquad \gamma=\frac{c}{12\phi_r}.
 \label{eq:temperature}
\end{equation}
We work at leading adiabatic order, $\kappa_1=\gamma/(2\pi T_1)\to0$ at fixed $\gamma u_2$ and $\gamma L$.

The chiral entropy fluxes are $s_{\rm out}=\pi cT/6$ and $s_{\rm in}=\pi cT_b/6$. Moving the early QES forward costs the entropy production rate $\sigma$, the change in horizon entropy plus the net entropy radiated~\cite{Zurek1982,Page1983,Bekenstein1974,Wall2012}. Moving the late QES backward costs $\nu$~\cite{Hollowood:2021stream}:
\begin{equation}
 \sigma=\dot S_{\rm BH}+s_{\rm out}-s_{\rm in},\qquad \nu=s_{\rm out}+s_{\rm in}-\dot S_{\rm BH}.
 \label{eq:rates}
\end{equation}

With both ordinary QESs on their endpoint branches, adding the costs for a shared surface at time $Y$ gives
\begin{align}
 2\Dq&\simeq\min_{u_2\le Y\le u_1}F(Y),\nonumber\\
 F(Y)&=\int_{u_2}^{Y}\sigma\,\dd u+\int_Y^{u_1}\nu\,\dd u.
 \label{eq:headline}
\end{align}
Writing $\varepsilon=(\sigma-\nu)/2$ isolates the dependence on $Y$:
\begin{equation}
 F(Y)=F(u_2)+2E(Y),\qquad E(Y)=\int_{u_2}^Y\varepsilon\,\dd u.
 \label{eq:runningmin}
\end{equation}

\paragraph{Evaporation into a constant-temperature bath.---}
For unperturbed evaporation into a bath at fixed $0\le T_b<T_1$, Eq.~\eqref{eq:temperature} gives
\begin{equation}
 T^2=T_b^2+(T_1^2-T_b^2)e^{-\gamma u},
\end{equation}
so the black hole cools toward $T_b$ without reaching it. We extend $B$ by increasing $u_1$ at fixed $u_2$. With $x=T_b/T$, Eq.~\eqref{eq:rates} gives
\begin{gather}
 \sigma=\pi c(T-T_b)^2/(12T)\ge0,\\
 \varepsilon=\dot S_{\rm BH}-s_{\rm in}=(\pi cT/12)(x^2-2x-1)<0,
\end{gather}
so $F$ decreases and its minimum is the late edge, $Y_*=u_1$. While the $AC$ wedge is connected, the entropy produced in the window equals the mutual information between the hole and the recent radiation at leading order (Appendix D):
\begin{equation}
 h-s_R=2\Dq\simeq F(u_1)=2\Pprod\simeq I(A{:}B),
 \label{eq:production}
\end{equation}
where
\begin{equation}
 2\Pprod\equiv\int_{u_2}^{u_1}\sigma\,\dd u.
\end{equation}
Purity gives $I(A{:}B)+I(A{:}C)=2S_A$, with $S_A\simeq S_{\rm BH}(u_1)$. Equation~\eqref{eq:phases} then gives the multipartite Page curve:
\begin{equation}
 \begin{aligned}
 \GM&\simeq\tfrac12\min\{I(A{:}B),I(A{:}C)\}\\
 &\simeq\max\{0,\min[\Pprod,S_{\rm BH}(u_1)-\Pprod]\}.
 \end{aligned}
 \label{eq:pagecurve}
\end{equation}
At a crossing of $I(A{:}B)$ and $I(A{:}C)$, $\GM$ peaks and $B$ gains a multipartite island. Its ordinary island appears only at $I(A{:}C)=0$.

\begin{figure}[!tb]
 \includegraphics[width=\columnwidth]{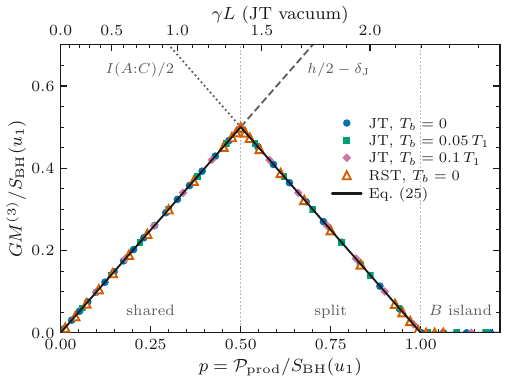}
 \caption{Multipartite Page curve in vacuum and cold baths. The lower of the shared (dashed) and split (dotted) branches gives Eq.~\eqref{eq:pagecurve} (solid). The top axis gives $\gamma L$ for the JT vacuum curve. Points use the full generalized entropies in JT ($c=12$, $2\pi T_1=1$, $S_0=0$, $\kappa_1=10^{-4}$, $\gamma u_2=1$) and RST ($u_2=2M$, $M=10^4$, units $N/6$).}
 \label{fig:pagecurve}
\end{figure}

With $p=\Pprod/S_{\rm BH}(u_1)$ the thresholds are $1/2$ and $1$. In vacuum ($S_0=0$), $p=(e^{\gamma L/2}-1)/2$ gives $\gamma L=2\log 2$ and $2\log 3$, respectively. For $T_b>0$ the total entropy produced is finite, so $p$ may cross both thresholds, only the first, or neither~\cite{SM}. The full JT and Russo--Susskind--Thorlacius (RST)~\cite{RST1992,HSS2020,GSST2020} results in Fig.~\ref{fig:pagecurve} agree with Eq.~\eqref{eq:pagecurve} to plotting accuracy.

\begin{figure*}[!t]
 \includegraphics[width=\textwidth]{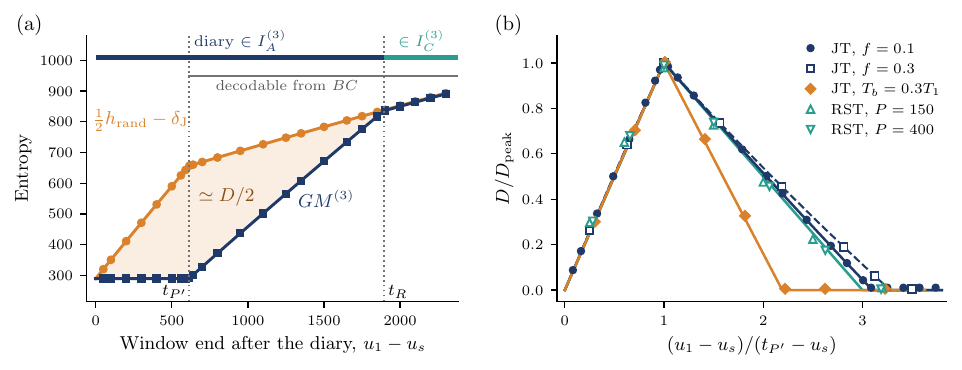}
 \caption{A diary in an old black hole. (a) $\GM=s_3+\Dq$ and the shifted benchmark $\tfrac12h_{\rm rand}-\delta_{\rm J}$ from the full JT entropies, for a pure diary at $\gamma u_s=1.2$ raising $T$ by $10\%$ (vacuum, parameters of Fig.~\ref{fig:pagecurve}). The diary passes from $I_A^{(3)}$ to $I_C^{(3)}$ at $t_R$; the shaded difference is $(D-s_R)/2\simeq D/2$. (b) $D$ for five histories, scaled by their leading-order $t_{P'}-u_s$ and peak: JT diaries raising $T$ by $10\%$ and $30\%$ (solid, dashed), a JT diary in a bath at $T_b=0.3T_1$, and RST pulses raising $S_{\rm BH}$ by $150$ and $400$ (units $N/6$). Lines: Eq.~\eqref{eq:diary}.}
 \label{fig:diary}
\end{figure*}

\paragraph{A random-state benchmark.---}
To test what the subsystem entropies alone predict, take a random state with the same $S_A,S_B,S_C$,
\begin{equation}
 |\Psi\rangle=|\psi\rangle_{AB_0C_0}|\Phi\rangle_{B_{\rm in}C_{\rm in}},
\end{equation}
with $B=B_0B_{\rm in}$ and $C=C_0C_{\rm in}$. The state $|\Phi\rangle$ consists of independent entangled pairs of total entropy $S_{\rm in}(B)=\pi cT_b L/6$, while $|\psi\rangle$ is a Haar-random pure state with log dimensions $S_A$, $S_B-S_{\rm in}(B)$, $S_C-S_{\rm in}(B)$, assumed to satisfy the triangle inequalities~\cite{SM}. The pairs increase $I(B{:}C)$ by $2S_{\rm in}(B)$ but leave $h(A{:}C)$ unchanged. Thus, at leading order~\cite{AFLR2021rtn,AFLR2022},
\begin{equation}
 h_{\rm rand}=\min\{I(A{:}B),I(B{:}C)-2S_{\rm in}(B)\},
 \label{eq:hrand}
\end{equation}
and
\begin{equation}
 GM^{(3)}_{\rm rand}\simeq\tfrac12\min\{h_{\rm rand},I(A{:}C)\}.
\end{equation}

Before the ordinary island transition, unperturbed evaporation gives (Appendix D)
\begin{gather}
 I(A{:}B)\simeq F(u_1),\\
 I(B{:}C)-2S_{\rm in}(B)\simeq F(u_2).
\end{gather} Since $F$ decreases,
\begin{equation}
 h_{\rm rand}\simeq F(u_1)\simeq 2\Dq,
\end{equation}
reproducing Eq.~\eqref{eq:pagecurve} even for $T_b>0$.

With the ordinary QESs on their endpoint branches ($\sigma\ge0$, $\nu>0$), the random state compares the endpoints of $F$, whereas gravity minimizes $F$ over the window. In the shared phase, Eqs.~\eqref{eq:headline} and~\eqref{eq:runningmin} give
\begin{equation}
 h_{\rm rand}-2\Dq\simeq2\bigl[\min\{0,E(u_1)\}-\min E\bigr]\ge0.
 \label{eq:bound}
\end{equation}
It is positive only if $E$ falls below both endpoint values inside the window, as an infalling diary makes it; Appendix E treats diaries that also shift the ordinary QESs.

\paragraph{A diary in an old black hole.---}
Let a pure diary fall into an old black hole that evaporates into vacuum, at a time $u_s$ inside the window~\cite{HaydenPreskill2007}. Its energy raises the horizon entropy by $J$, so $E$ jumps by $J$ (by $J-S_{\rm d}$ if the diary carries entropy $S_{\rm d}$). We follow the window end $u_1$. Until the new Page time $t_{P'}$, when
\begin{equation}
 S_{\rm BH}(t_{P'})=S_{\rm BH}(u_s^-)+\int_{u_s}^{t_{P'}}s_{\rm out}\,\dd u,
\end{equation}
the ordinary surface of $A$ stays about a scrambling time before the diary, so the radiation cannot decode it~\cite{Penington:2019npb}. The shared surface also stays behind, and Appendix E gives, for $u_2<u_s<u_1$,
\begin{align}
 D\equiv h_{\rm rand}-2\Dq\simeq{}&2\max\bigl\{0,\min\bigl[E(u_1)-E(u_s^-),\nonumber\\
 &{\textstyle\int_{u_s}^{u_1}}s_{\rm out}\,\dd u,\,-E(u_s^-)\bigr]\bigr\}.
 \label{eq:diary}
\end{align}
For a pure diary in vacuum the three entries are the net horizon entropy gain since infall, the entropy radiated since then, and the horizon entropy lost in the window before infall. With enough pre-diary radiation the third does not bind. Then $D$ rises with the second entry until $t_{P'}$ and falls with the first until $t_R$, when $E(t_R)=E(u_s^-)$ and the shared surface jumps past the diary. In vacuum this gives
\begin{equation}
 S_{\rm BH}(t_R)=S_{\rm BH}(u_s^-)+S_{\rm d},
\end{equation}
with $S_{\rm d}=0$ for a pure diary. For a small diary the rates are nearly constant. Writing $r=s_{\rm out}/|\varepsilon|$, we obtain
\begin{equation}
 \begin{gathered}
 t_R-u_s=(1+r)(t_{P'}-u_s),\\
 D_{\rm peak}=\frac{2r(J-S_{\rm d})}{1+r}.
 \end{gathered}
 \label{eq:memory}
\end{equation}
In two-dimensional vacuum $\dot S_{\rm BH}=-\pi cT/12$, so $r=2$. A constant bath at $T_b<T$ gives
\begin{equation}
 r=2T^2/(T^2+2TT_b-T_b^2).
\end{equation}
For a four-dimensional Schwarzschild hole emitting photons and gravitons, greybody factors give a Zurek--Page ratio $r=1.485$~\cite{Zurek1982,Page1983,Page2013,SM}. If the two-dimensional relation between surface costs and entropy fluxes extends to four dimensions, the handover would occur $2.48$ decoding delays after infall and the growth rate of $\GM$ would drop by a factor of $5.1$.

In Fig.~\ref{fig:diary}(a) the shared partition dominates throughout, so $\GM=s_3+\Dq$. Until $t_{P'}$ both $Q_1$ and $Q_3$ stay behind the diary and $\GM$ is frozen. At $t_{P'}$, $Q_1$ jumps past the diary and the radiation $BC$ can decode it. For $t_{P'}<u_1<t_R$, the diary lies in the entanglement wedge of $BC$ but in none of the individual wedges of $A$, $B$ or $C$. Yet the shared partition still assigns the diary to $I_A^{(3)}$. At $t_R$, $Q_3$ jumps past the diary and transfers it to $I_C^{(3)}$, while the wedges of $A$, $B$, $C$ and their unions do not change. The diary remains in the wedge of $BC$, not that of $C$ alone.

At $t_R$ the growth rate of $\GM$ drops from $\nu/2$ to $\sigma/2$, by a factor $(r+1)/(r-1)$, or $3$ in two-dimensional vacuum. Until $t_R$ the random-state value exceeds $\GM$ by $D/2$ at leading order. At $t_R$ both $\GM$ and the Markov gap change slope, while $S_A,S_B,S_C$ remain smooth [Fig.~\ref{fig:junction}(c)]. Decoding fixes $t_{P'}$~\cite{Penington:2019npb}, which Waghmare relates to a change in the Markov order of the multi-time radiation process~\cite{Waghmare2026}. The multipartite islands identify a second time, $t_R$. In vacuum, the leading-order advantage of the best temporal split is
\begin{equation}
 D/2\simeq\min\{S_A,S_C\}-\min_{u_2\le u\le u_1} S(AB_+(u)),
\end{equation}
where $B_+(u)$ is the radiation in $B$ emitted after $u$. In a thermal bath, $S(AB_+(u))$ is replaced throughout, including at both endpoints, by $\widetilde K(u)=S(AB_+(u))-S_{\rm in}(B_+(u))$ [Eq.~\eqref{eq:bestsplit}]. A single random state can only assign all of $B$ to $A$ or to $C$, whereas the shared surface, like a random tensor chain with the same fluxes~\cite{AFLR2026rtn4}, splits $B$ at the best place, $u_s$ until $t_R$. Scanning all splits of $B$ would also find $t_R$; $S_A$, $S_B$ and $S_C$ alone do not.

Figure~\ref{fig:diary} tests Eq.~\eqref{eq:diary} against the full generalized entropies. For finite JT diaries we retain the temperature variation; Eq.~\eqref{eq:memory} is the small-diary limit. In Fig.~\ref{fig:diary}(a), $t_{P'}-u_s=612.5$ and $t_R-u_s=1893.7$, giving a ratio of $3.09$ versus the predicted $3.10$. The peak of $D$ is $735$ versus $732$, and the growth rate of $\GM$ drops by a factor of $3.0$. An independent solver confirms this case, and smoothing the shock changes the ratio by at most $1\%$~\cite{SM}. The ratios for a $30\%$ temperature increase, a thermal bath and a diary with $S_{\rm d}=200$ are $3.27$, $2.18$ and $3.05$, respectively, compared with predictions of $3.28$, $2.19$ and $3.06$. The two RST pulses give $3.07$ and $3.03$ versus $3$.

\paragraph{Discussion.---}
The shared surface of the multipartite island formula plays two roles. Its competition with two separate endpoints predicts when the late radiation first acquires a multipartite island. As the reflected-entropy cross-section, it records how the entropy fluxes evolved, which infalling matter makes sharp through the handover of a diary. Whether the small-diary delay ratio $1+r$ survives beyond two dimensions remains open.

The statements about the Markov gap need only the reflected-entropy island rule in the connected sector; those about $\GM$ also need the shared partition to dominate, as it does throughout Fig.~\ref{fig:diary}(a)~\cite{SM}. Reflected multi-entropy extends this probe to mixed states~\cite{BasuWenXu:2026rme}. A uniform error bound for interior minima of $F$, and for surfaces that stay behind infalling matter, remains open.

\begin{acknowledgments}
The authors are supported by the NSFC Grant No.~12447108 and the Shing-Tung Yau Center of Southeast University. MX is supported by the SEU Innovation Capability Enhancement Plan for Doctoral Students (Grant No.~CXJH\_SEU~26163). AI-based tools assisted with algebraic exploration, numerical code, literature organization, and manuscript preparation. The authors are responsible for the scientific content and its final verification.
\end{acknowledgments}

\nocite{DevetakWinter2005,TakayanagiUmemoto2018,Nguyen2018EP,AFLR2021rtn,AFLR2022,Almheiri:2019psf,Almheiri:2019qdq,CMR2020,DF2019,GSST2020,Gadde:2022cqi,HSS2020,HTT2024,IMN2025,Iizuka:2024bhmulti,IizukaNishida:2025genuine,LCZ2020,PWW2022,RST1992}
\bibliography{references}
\clearpage
\onecolumngrid
\section*{END MATTER}
\twocolumngrid
\raggedbottom

\setcounter{equation}{0}
\renewcommand{\theequation}{A\arabic{equation}}
\renewcommand{\theHequation}{\theequation}
\paragraph{Appendix A: Replica normalization and topology.---}
We derive the interface term in Eq.~\eqref{eq:island} in a common UV scheme. We keep the boundary replica labels fixed and assume a differentiable replica-symmetric family near $n=1$. At fixed ordinary fields, with $W_{\rm mat}=-\log Z_{\rm mat}$,
\begin{equation}
 W_{{\rm mat},n}^{(q)}-n^{q-1}W_{{\rm mat},1}=(n-1)n^{q-2}S_{{\rm mat},n}^{(q)}.
 \label{eq:matterresponse}
\end{equation}
The quotient by $\mathbb Z_n^{q-1}$ has a cone of opening angle $2\pi/n$ at each interface, so the gravitational action changes by
\begin{equation}
 \begin{split}
 &n^{q-1}(1-1/n)\sum_\alpha A_\alpha/(4G_{\rm ren})\\
 &\quad=(n-1)n^{q-2}\sum_\alpha A_\alpha/(4G_{\rm ren})
 \end{split}
\end{equation}
at first order, giving Eq.~\eqref{eq:replicaexpansion}. Stationarity removes the first-order effect of implicit changes of the ordinary fields.

Our Euclidean JT action is~\cite{Jackiw:1984je,Teitelboim:1983ux,AlmheiriPolchinski2015,Maldacena:2016upp}
\begin{equation}
 I_{\rm JT}=-S_0\chi-\frac1{4\pi}
 \left[\int\!\sqrt g\,\phi(R+2)+2\int_{\partial}\!\sqrt h\,\phi_bK\right]+I_{\rm ct},
 \label{eq:JTaction}
\end{equation}
with Euler characteristic $\chi$ and counterterms $I_{\rm ct}$. Boundary conditions $\dd s_{\partial}=\dd u/\epsilon,\qquad \phi_b=\phi_r/\epsilon$ give
\begin{equation}
 I_{\rm Sch}=-\phi_r\int\{f,u\}\dd u/(2\pi).
\end{equation}
In the shared branch the gravitational monodromy has $n$ cycles of length $n$; its $n$ disks give one $S_0$ relative to the $n^2$ normalization disks. In the split sequence $C|B|A$ the two interface translations generate $\mathbb Z_n^2$. The cover is connected, with $\chi=n^2-2n(n-1)$ and $n$ boundaries, hence genus $(n-1)(n-2)/2$ and two units of $S_0$. At $n=2$ it is an annulus, a double trumpet $\dd\rho^2+\cosh^2\!\rho\,\dd\theta^2$ whose only source-free dilaton, $\sinh\rho$, is odd under the deck map; the saddle therefore requires matter stress, as replica wormholes do~\cite{Hollowood:2024renyi}. In the factorized matter channel the functional is $G_1(Q_1)+G_2(Q_2)$, and its stationarity equations decouple.

\emph{Index-two split sector.}---At $n=2$ the split matter correlator is a torus partition function~\cite{LuninMathur2001,HTT2024} with the factorized and shared~\cite{Zamolodchikov1987} limits. Its positivity bounds the split matter entropy from above by its factorized value. This checks fixed $n\to1$ endpoints, not a backreacted index-two saddle~\cite{SM}.

\setcounter{equation}{0}
\renewcommand{\theequation}{B\arabic{equation}}
\paragraph{Appendix B: The static shared endpoint.---}
We test Eq.~\eqref{eq:island} in the shared partition against the gravitational replica equations, then show that its extremum is a global minimum. In equilibrium set $k=2\pi T$, $\Phi=k\phi_r$ and $\kappa=c/(12\Phi)$. The exterior metric is $k^2(-\dd t^2+\dd x^2)/\sinh^2(kx)$ for $x<0$, with dilaton $\phi(-a)=\Phi\coth(ka)$. With proper cutoffs $\epsilon_a,\epsilon_i$ in a common scheme,
\begin{equation}
 G_i(a)=S_0+\Phi\coth(ka)
 +\frac c6\log\frac{4\sinh^2[k(a+b_i)/2]}{k\epsilon_a\epsilon_i\sinh(ka)}.
 \label{eq:staticG}
\end{equation}
The equal-dimension three-point function gives Eq.~\eqref{eq:identity} with the same proper cutoffs. Define $\mathsf A=e^{-ka}$, $\mathsf B_i=e^{kb_i}$ and
\begin{equation}
 \mathcal M(\mathsf A)=\sum_{i=1}^2\frac{\mathsf A}{\mathsf B_i-\mathsf A}-\frac{2\mathsf A^2}{1-\mathsf A^2}.
\end{equation}
At first order in $n-1$, the Schwarzian and conformal-welding response has vanishing $SL(2,\mathbb R)$ Fourier modes. Projecting the Ward-identity source onto these modes~\cite{Almheiri:2019qdq} requires
\begin{equation}
 \frac c6\mathcal M(\mathsf A)=\frac{4\Phi\mathsf A^2}{(1-\mathsf A^2)^2},
 \label{eq:welding}
\end{equation}
which is precisely stationarity of the shared functional~\cite{SM}.

For uniqueness, put $h_i=(1-{\mathsf B}_i{\mathsf A})/({\mathsf B}_i-{\mathsf A})$ and
\begin{equation}
 F_i=\kappa(1-{\mathsf A}^2)h_i-{\mathsf A}.
\end{equation}
Each $F_i$ decreases strictly from a positive to a negative value on $0<{\mathsf A}<1/{\mathsf B}_i$ and is negative beyond. The shared equation uses $F_3=(F_1+F_2)/2$, whose root obeys ${\mathsf A}_2<{\mathsf A}_3<{\mathsf A}_1$ since $h_1>h_2$. Because
\begin{equation}
 G_i'(a)=\frac{4k\Phi{\mathsf A}F_i({\mathsf A})}{(1-{\mathsf A}^2)^2},\quad
 \mathcal S_{\rm sh}^{(3)\prime}(a)=\frac{4k\Phi{\mathsf A}F_3({\mathsf A})}{(1-{\mathsf A}^2)^2},
 \label{eq:minproof}
\end{equation}
and ${\mathsf A}$ decreases with $a$, the extrema are global minima. Expanding gives
\begin{equation}
 \Dq=(c\kappa/24)(e^{-kb_1}-e^{-kb_2})^2+O(c\kappa^2).
\end{equation}

\setcounter{equation}{0}
\renewcommand{\theequation}{C\arabic{equation}}
\paragraph{Appendix C: A brane-world check.---}
A doubly holographic calculation tests Eq.~\eqref{eq:island} itself: its value, its shared endpoint and the competition between partitions. Take the static slice of AdS$_3$/BCFT$_2$,
\begin{equation}
 \dd s^2=\ell_3^2(\dd x^2+\dd z^2)/z^2,\qquad c=3\ell_3/(2G_3),
\end{equation}
and the BCFT on $x>0$. In the coordinates
\begin{equation}
 x=-y\tanh\rho,\qquad z=y\,{\rm sech}\,\rho,
\end{equation}
an end-of-the-world brane without matter of its own sits at $\rho=\rho_0\ge0$, with tension $T_Q=\tanh\rho_0/\ell_3$~\cite{Takayanagi:2011zk}. In the brane-world description the bath CFT extends onto the brane, coupled to induced gravity; for large $\rho_0$, integrating out this CFT gives minus the Liouville action~\cite{SuzukiTakayanagi2022}. Keeping the CFT explicit, the endpoint of a bulk curve on the brane is a QES~\cite{Chen:2020uac,SuzukiTakayanagi2022}. Multi-entropy is given by webs of extremal curves with trivalent vertices whose legs may end on the brane~\cite{Gadde:2022cqi,BasuXu:2026bcft}. Here $A=[0,b_1]$, $B=[b_1,b_2]$ with $L=b_2-b_1$, $C=[b_2,\infty)$, and $\mu\equiv b_2/b_1$.

With a proper cutoff $\ell_3$ on the brane and the endpoint at $y=\alpha$, the island functional of the shared partition, Eq.~\eqref{eq:identity}, is
\begin{equation}
 \mathcal S_{\rm isl}(\alpha)=\frac c6\log
 \frac{8(b_1+\alpha)(b_2+\alpha)L\cosh\rho_0}
 {3\sqrt3\epsilon^2\alpha},
 \label{eq:braneisl}
\end{equation}
minimized at $\alpha=w=\sqrt{b_1b_2}$. In the bulk, curves of constant $y$ are geodesics orthogonal to the brane, so a leg that ends on it contributes $\ell_3\rho_0$ additively. The stationary Y web, found without the island formula, ends at $y=w$ and has its vertex at
\begin{gather}
 x_\star=w(4w-b_1-b_2)/[2(b_1+b_2-w)],\\
 z_\star^2=w^2-x_\star^2,
\end{gather}
with length
\begin{equation}
 \frac{\mathcal L_\star}{4G_3}
 =\frac c6\log\frac{4L(\sqrt{b_1}+\sqrt{b_2})^2}
 {3\sqrt3\epsilon^2}+\frac{c\rho_0}{6}.
 \label{eq:branevalue}
\end{equation}
Replacing $\rho_0$ by $\log(2\cosh\rho_0)$ turns it into the minimum of Eq.~\eqref{eq:braneisl}. The split web, two geodesics ending orthogonally at $y=b_1$ and $y=b_2$, turns into $g_1+g_2$ in the same way, in the factorized channel. The island values thus exceed the bulk ones by
\begin{equation}
 \delta=(c/6)\log(1+e^{-2\rho_0})
\end{equation}
in the shared partition and $2\delta$ in the split one. Both vanish in the large-tension limit, the regime of the brane-world description, where the island and bulk results match; at finite tension a counterterm $-\delta$ per endpoint, fixed by one interval, removes them.

With $X=e^{\rho_0}$ in the bulk and $X=2\cosh\rho_0$ in the island formula, the shared partition gives way to the split one at
\begin{equation}
 (\mu-1)(1+\sqrt \mu)^2=3\sqrt3\,\mu X,
\end{equation}
where $\widetilde I>0$, and $B$ gains its ordinary island later, at
\begin{equation}
 \sqrt \mu=X+\sqrt{X^2+1}.
\end{equation}
Both descriptions therefore order the three phases of Eq.~\eqref{eq:phases} alike, and the web lies in the bulk wherever it dominates, for every $\rho_0\ge0$~\cite{SM}. The cross-section of $A{:}C$, the circle of radius $w$ about the origin, passes through the web vertex and ends at the shared endpoint; while the $AC$ wedge is connected, twice its length gives Eq.~\eqref{eq:SRisland} with the same $X$. A brane with matter of its own leads instead to defect extremal surfaces and webs~\cite{Deng:2020ent,BasuWenXu:DEW}.

\setcounter{equation}{0}
\renewcommand{\theequation}{D\arabic{equation}}
\paragraph{Appendix D: From generalized entropies to fluxes.---}
Take $\dd s^2=-4\dd X^+\dd X^-/(X^--X^+)^2$, put $X^+=f(Y)$, and define $\zeta=[X^--f(Y)]/f'(Y)$, $d_i=[f(t-b_i)-f(Y)]/f'(Y)$ and $\mathcal L_f=f''/f'$. The background and the dilaton obey
\begin{gather}
 f'=\psi^{-2},\qquad \psi''=\pi^2T^2\psi,\\
 \phi=\phi_r(\mathcal L_f+2/\zeta).
\end{gather}
Incoming modes are thermal at $T_b$, with flux $\pi cT_b^2/12$, which gives Eq.~\eqref{eq:temperature}. With
\begin{equation}
 H(v_a,v_b)=\sinh[\pi T_b(v_a-v_b)]/(\pi T_b),
\end{equation}
the exact generalized entropy is, up to common cutoff constants,
\begin{align}
 G_i={}&S_0+\phi_r(\mathcal L_f+2/\zeta)
 +\frac c6\log\frac{2H(t+b_i,Y)(\zeta-d_i)}{\zeta}\nonumber\\
 &+\frac c{12}\log\frac{f'(Y)}{f'(t-b_i)}.
 \label{eq:exactG}
\end{align}
QESs extremize it in $Y$ and $X^-$; the shared QES extremizes $G_1+G_2$. With $k=2\pi T(u_1)$, $\kappa=\gamma/k$ and $x=T_b/T$, the late-end branch with $0\le x<1+\sqrt2$, away from the crossover, obeys
\begin{equation}
 k(Y_1-Y_3)\simeq\log[(3+2x-x^2)/(1+2x-x^2)]=\log(\nu/|\varepsilon|).
\end{equation}

\emph{Constant-bath accounting.}---Subtracting Eq.~\eqref{eq:exactG} gives
\begin{equation}
 2\Dq=D_{\rm g}+D_{\rm o}+D_{\rm in}+D_{\rm loc},
\end{equation}
with
\begin{align}
 D_{\rm g}&=\phi(Q_3)-\phi(Q_2),\nonumber\\
 D_{\rm loc}&=G_1(Q_3)-G_1(Q_1)=O(c),\nonumber\\
 D_{\rm o}&=\frac c6\log\frac{1-d_2(Y_3)/\zeta_3}{1-d_2(Y_2)/\zeta_2}
 +\frac c{12}\log\frac{f'(Y_3)}{f'(Y_2)},\nonumber\\
 D_{\rm in}&=\frac c6\log\frac{H(\ell_3)}{H(\ell_2)},\qquad \ell_j=t+b_2-Y_j.
 \label{eq:accounting}
\end{align}
For $\ell_3<\ell_2$, monotonicity of $(1-e^{-z})/z$ gives
\begin{equation}
 (c/6)\log(\ell_3/\ell_2)\le D_{\rm in}+(\pi cT_b/6)(Y_3-Y_2)\le0.
\end{equation}

The horizon term is the change of $S_{\rm BH}$ and the outgoing logarithms give the emitted chiral entropy. Define $\bar T=T[(u_1+u_2)/2]$, $\bar\kappa=\gamma/(2\pi\bar T)$ and $\lambda=2\pi\bar TL$. With $\ell_\kappa=\log(1/\bar\kappa)$ and $Y_2=u_2-O(\ell_\kappa/\bar T)$, $Y_3=u_1-O(\ell_\kappa/\bar T)$, their sum is
\begin{equation}
 2\Dq=\int_{u_2}^{u_1}\sigma\,\dd u+O(c\ell_\kappa)+O(c\bar\kappa\lambda)
\end{equation}
for $\ell_\kappa\ll\lambda$, $\bar\kappa\lambda=O(1)$, and $0\le x<1+\sqrt2$ throughout, bounded away from both $1$ and $1+\sqrt2$. These conditions, $\sigma>0$ and $\varepsilon<0$ bounded away from zero, make $F$ strictly decreasing, so the result is $F(u_1)$ of Eq.~\eqref{eq:headline}; it does not cover interior minima. The same accounting at the ordinary QESs gives the leading-order entropies
\begin{align}
 S_A&\simeq S_{\rm BH}(u_1),\qquad S_B\simeq\int s_{\rm out}\,\dd u+S_{\rm in}(B),\nonumber\\
 S_C&\simeq S_{\rm BH}(u_2)+\int s_{\rm in}\,\dd u+S_{\rm in}(B),
 \label{eq:leadingS}
\end{align}
while $B$ has no ordinary island. The integrals run over the window; we omit common cutoff constants. Thus $I(A{:}B)\simeq F(u_1)$ and $I(B{:}C)-2S_{\rm in}(B)\simeq F(u_2)$.

\setcounter{equation}{0}
\renewcommand{\theequation}{E\arabic{equation}}
\paragraph{Appendix E: Surfaces behind infalling matter.---}
Take $S_B=S_{\rm mat}(B)$ and $\sigma\ge0$, but allow $\nu<0$. Moving either ordinary QES back to $Y$ costs $\int_Y^{u_i}\nu\,\dd u$; moving the early one forward costs $\int_{u_2}^Y\sigma\,\dd u$. Write
\[
 O(Y,u)=\int_Y^u s_{\rm out}\,\dd u',\quad
 \hat E(u)=\min_{Y\le u}\{E(Y)+O(Y,u)\}.
\]
Since $\nu=s_{\rm out}-\varepsilon$, the ordinary minima lower $S_A$ and $S_C$ in Eq.~\eqref{eq:leadingS} by $\alpha=E(u_1)-\hat E(u_1)$ and $\chi=-\hat E(u_2)$, respectively. Relative to the endpoint candidates, the shared cost is $F(u_2)+2E(Y)$ in the window and gains $2O(Y,u_2)$ for $Y<u_2$. Thus, with
\begin{equation}
 M=\min\{\hat E(u_2),\min_{[u_2,u_1]}E\},
\end{equation}
subtracting the selected ordinary minima gives
\begin{align*}
 2\Dq&\simeq F(u_2)+2M+\alpha+\chi,\\
 I(A{:}B)&\simeq F(u_1)-\alpha+\chi,\\
 I(B{:}C)-2S_{\rm in}(B)&\simeq F(u_2)+\alpha-\chi.
\end{align*}
Using $F(u_1)-F(u_2)=2E(u_1)$ in Eq.~\eqref{eq:hrand} yields
\begin{equation}
 h_{\rm rand}-2\Dq\simeq2\bigl[\min\{\hat E(u_1),\hat E(u_2)\}-M\bigr]\ge0.
 \label{eq:boundgen}
\end{equation}
Every candidate in $\hat E(u_1)$ is at least $M$. If $\nu\ge0$ throughout the history, $\hat E=E$ and Eq.~\eqref{eq:boundgen} reduces to Eq.~\eqref{eq:bound}. If $\varepsilon\le0$ in the window,
\begin{equation}
 M=\min\{\hat E(u_2),E(u_1)\},
\end{equation}
so the difference vanishes even if an earlier cut competes.

\emph{One diary.}---Let $E$ jump by $J-S_{\rm d}>0$ at $u_s$, with $\varepsilon<0$ and $\nu>0$ elsewhere. Write $X=E(u_1)-E(u_s^-)$ and $O_s=O(u_s,u_1)$. Then $\hat E(u_2)=0$,
\begin{gather}
 \hat E(u_1)=E(u_s^-)+\min(X,O_s),\\
 M=E(u_s^-)+\min(X,0),
\end{gather}
giving Eq.~\eqref{eq:diary}. The ordinary surface of $A$ and the shared surface pass the diary at $X=O_s$ and $X=0$, respectively. For a small diary,
\begin{gather}
 X\simeq J-S_{\rm d}-|\varepsilon|(u_1-u_s),\\
 O_s\simeq s_{\rm out}(u_1-u_s)
\end{gather}
give Eq.~\eqref{eq:memory} if $-E(u_s^-)\ge D_{\rm peak}/2$. Before $t_{P'}$, $2\Dq$ is frozen; until $t_R$ it follows $F(u_2)+2E(u_s^-)$ at rate $\nu$, then $F(u_1)$ at rate $\sigma$.

\clearpage
\setcounter{secnumdepth}{1}\setcounter{section}{0}\setcounter{equation}{0}\setcounter{figure}{0}\setcounter{table}{0}
\renewcommand{\thesection}{S\arabic{section}}
\renewcommand{\theHsection}{S\arabic{section}}
\numberwithin{equation}{section}
\renewcommand{\theequation}{\thesection.\arabic{equation}}
\renewcommand{\theHequation}{\theequation}
\renewcommand{\thefigure}{S\arabic{figure}}\renewcommand{\theHfigure}{S\arabic{figure}}
\renewcommand{\thetable}{S\arabic{table}}\renewcommand{\theHtable}{S\arabic{table}}
\begin{center}\textbf{\large Supplemental Material}\end{center}

The first five sections give the assumptions behind the two island transitions, the domain of the Markov-gap identity, two static tests of the multipartite island formula (conformal welding and a brane-world model), and a finite-index test of the split matter channel. Sections~\ref{sec:jt} and~\ref{sec:rst} evaluate the Page curve. Section~\ref{sec:random} gives the random-state benchmark and its relation to the rate functional. Section~\ref{sec:diary} gives the diary calculations behind Letter Fig.~\ref{fig:diary}, and Section~\ref{sec:numerics} quantifies the numerical errors. Section~\ref{sec:signal} tests the tripartite signal inequality of Ref.~\cite{BKCMR2026} in the same setup. Equations with an S prefix belong to this Supplement; all other equation numbers refer to the Letter or its appendices.

\section{Two island transitions from the shared and split partitions}\label{sec:partitions}
We compare the shared partition ($C|A$) and the split partition ($C|B|A$) of Letter Fig.~\ref{fig:junction}(b). In the windows of interest $S_A=g_1$ and $S_C=g_2$. With $g_3=G_1(Q_3)+G_2(Q_3)$, the two multi-entropies are
\begin{equation}
 S_{\rm sh}^{(3)}=\tfrac12[g_3+S_{\rm mat}(B)]+s_3,\qquad
 S_{\rm sp}^{(3)}=g_1+g_2.\label{eq:candidates}
\end{equation}
In the shared partition $Q_3$ separates $C$ from $A$. In the split partition each QES twist fuses with the inverse twist at its bath endpoint, and $B$ occupies the interval between $Q_2$ and $Q_1$. We normalize the factorized conformal blocks to unity. Appendix A derives the topology of the two replica covers.

\paragraph{Why the two transitions are distinct.}
The split multi-entropy and the ordinary island contribution to $S_B$ have the same endpoint functional, $G_1(Q_1)+G_2(Q_2)$, but enter different comparisons. With $\widetilde I=g_1+g_2-S_{\rm mat}(B)$ and $K=s_3+\Dq$,
\begin{gather}
 S_{\rm sh}^{(3)}-S_{\rm sp}^{(3)}=K-\tfrac12\widetilde I,\\
 S_B=\min\{S_{\rm mat}(B),g_1+g_2\}.
\end{gather}
For $K>0$ the branch comparison gives the following possibilities away from degeneracies:
\begin{center}
\begin{tabular}{llll}
\toprule
Condition & Partition & Ordinary island of $B$ & $\GMc$\\
\midrule
$\widetilde I>2K$ & shared & absent & $K$\\
$0<\widetilde I<2K$ & split & absent & $\widetilde I/2$\\
$\widetilde I<0$ & split & present & $0$\\
\bottomrule
\end{tabular}
\end{center}
The multipartite island of $B$ first appears when the two partitions exchange dominance at $\widetilde I=2K$. Its ordinary island appears at $\widetilde I=0$, within the split partition. Thus two partitions give three phases if the growing window crosses both thresholds. This ordering requires $K>0$. Appendix B establishes $\Dq\ge0$ on the static slice; in evaporating geometries we compare the evaluated entropies as in Letter Eq.~(\ref{eq:phases}).

\section{When the shared surface computes the Markov gap}\label{sec:reflected}
The reflected-entropy island rule~\cite{CMR2020,LCZ2020} selects the cross-section of the $AC$ wedge. This cross-section can remain at $Q_3$ when the multipartite partition changes from shared to split.

\paragraph{Matter normalization.}
For the adjacent vacuum-like matter regions, the reflected replica limit takes
$n\to1$ at fixed even purification index $m$, then $m\to1$~\cite{DF2019,CMR2020}.
The normalized three-point coefficient is
\begin{gather}
 \mathcal C_{n,m}=(2m)^{-4h_n},\qquad h_n=\frac c{24}(n-n^{-1}),\\
 s_R=-\left.\partial_n\log\mathcal C_{n,m}\right|_{n=m=1}=\frac c3\log2.
\end{gather}
It is independent of the multipartite coefficient $C_n^{(3)}$. The matter
reflected entropy is the sum of the two adjacent entropies minus their union,
plus $s_R$; adding the two gravitational endpoint terms gives the Letter's
Eq.~(\ref{eq:SRisland}).

\paragraph{Domain of the geometric identity.}
In the connected sector $S_B=S_{\rm mat}(B)$ and the reflected-entropy cross-section is $Q_3$. Subtracting $I(A{:}C)=g_1+g_2-S_{\rm mat}(B)$ from Letter Eq.~(\ref{eq:SRisland}) gives
\begin{equation}
 h(A{:}C)-s_R=g_3-g_1-g_2=2\Dq.
\end{equation}
In the leading Page curve the shared and split multi-entropies cross at $p=1/2$, but the $AC$ wedge stays connected until $p=1$. The identity therefore continues to hold in the split phase with $\widetilde I>0$. Once $B$ acquires its ordinary island, the wedge disconnects and the identity no longer applies. For example, at $\kappa_1=10^{-4}$ and $\gamma L=2.4$ in vacuum, $\widetilde I=-584.5$ and $\GMc=0$; the continuation $s_R+2\Dq\approx4238.6$ is not the Markov gap.

\section{Static check from conformal welding}\label{sec:weldingdetails}
Appendix B gives the static entropy and the resulting solvability condition. The following evaluates the zero-mode projection explicitly, using $k=2\pi T$, $\Phi=k\phi_r$ and $\kappa=c/(12\Phi)$.
The map $z=e^{k(x+it_E)}$ puts the QES at ${\mathsf A}=e^{-ka}$ and the bath twists at ${\mathsf B}_i=e^{kb_i}$, with Weyl factors $(1-{\mathsf A}^2)/2$ and $k{\mathsf B}_i$. The three-point function $C_n^{(3)}\prod_{i<j}|z_i-z_j|^{-\Delta_n}$, $\Delta_n=c(n^2-1)/12$, then gives
\begin{equation}
 S_{\rm mat}^{(3)}=\frac c6\log\frac{8\sinh\frac{k(a+b_1)}2\sinh\frac{kL}2\sinh\frac{k(a+b_2)}2}
 {k^2\epsilon_a\epsilon_1\epsilon_2\sinh(ka)}+s_3,
 \label{eq:threepoint}
\end{equation}
which, with one $S_0+\phi$ and the interval entropy $S_{\rm mat}(B)$, proves Eq.~\eqref{eq:identity}.

For the gravitational check, set $\tau=kt_E$ and $\vartheta=\tau+(n-1)\eta(\tau)$; conformal welding joins disk and bath coordinates across this boundary~\cite{Almheiri:2019qdq}. The Schwarzian variation is proportional to $\eta'''+\eta'$, and both it and the welding response have vanishing $m=0,\pm1$ Fourier components. The $m=1$ projection of the boundary-energy equation therefore requires
\begin{equation}
 \int_0^{2\pi}\!e^{-i\tau}
 [\kappa\mathcal F_3-\partial_\tau R_{\mathsf A}]\,\dd\tau=0,
 \label{eq:welding_detail}
\end{equation}
with cone source
\begin{equation}
 R_{\mathsf A}=-(1-{\mathsf A}^2)^2/|1-{\mathsf A}e^{i\tau}|^4.
\end{equation}
The Ward identity fixes
\begin{equation}
 \mathcal F_3=-ie^{2i\tau}P(e^{i\tau})+\mathrm{c.c.},
\end{equation}
where
\begin{equation}
 P(z)=\sum_{x}
 \left[\frac1{(z-x)^2}-\frac1{z-x}\sum_{y\ne x}\frac1{x-y}\right],
 \label{eq:P}
\end{equation}
summed over $x,y\in\{{\mathsf A},{\mathsf B}_1,{\mathsf B}_2\}$. With
\begin{equation}
 \mathcal M({\mathsf A})={\mathsf A}/({\mathsf B}_1-{\mathsf A})+{\mathsf A}/({\mathsf B}_2-{\mathsf A})-2{\mathsf A}^2/(1-{\mathsf A}^2),
\end{equation}
residues give
\begin{align}
 \int_0^{2\pi}\!e^{-i\tau}\mathcal F_3\dd\tau
 &=-2\pi i\frac{1-{\mathsf A}^2}{{\mathsf A}}\mathcal M({\mathsf A}),\nonumber\\
 \int_0^{2\pi}\!e^{-i\tau}\partial_\tau R_{\mathsf A}\dd\tau
 &=-\frac{4\pi i{\mathsf A}}{1-{\mathsf A}^2}.
 \label{eq:residues}
\end{align} Solvability is thus
\begin{equation}
 (c/6)\mathcal M({\mathsf A})=4\Phi{\mathsf A}^2/(1-{\mathsf A}^2)^2,
\end{equation}
exactly the extremum of Eq.~\eqref{eq:identity}. The gravitational replica equations for the tripartite cover therefore select the shared extremum of Letter Eq.~(\ref{eq:island}); Section~\ref{sec:brane} tests the same formula independently in a doubly holographic model.

\section{The brane-world check}\label{sec:brane}
Appendix C tests the multipartite island formula in static AdS$_3$/BCFT$_2$ with an end-of-the-world brane that carries no matter of its own. This section derives every input that Appendix C uses.

\paragraph{Setup.}
The static slice of the bulk is
\begin{equation}
 \dd s^2=\ell_3^2(\dd x^2+\dd z^2)/z^2,
\end{equation}
with $c=3\ell_3/(2G_3)$, and the BCFT lives on $x>0$. In the coordinates $x=-y\tanh\rho$, $z=y\,{\rm sech}\,\rho$ the metric is
\begin{equation}
 \dd s^2=\ell_3^2\Bigl[\dd\rho^2+\cosh^2\rho\,\frac{\dd y^2}{y^2}\Bigr],
 \label{eq:slicing}
\end{equation}
with $y=\sqrt{x^2+z^2}$. The half-line $x>0$ is reached as $\rho\to-\infty$. The brane sits at $\rho=\rho_0\ge0$, the bulk is $\rho<\rho_0$, and the Neumann condition without brane matter fixes the brane tension at $T_Q=\tanh\rho_0/\ell_3$~\cite{Takayanagi:2011zk}. The boundary regions are $A=[0,b_1]$, $B=[b_1,b_2]$ and $C=[b_2,\infty)$, with $L=b_2-b_1$, $\mu=b_2/b_1$ and cutoff $z=\epsilon$.

\paragraph{The brane-world description.}
In the three-dimensional description the brane has tension $T_Q$ and no matter of its own. In the two-dimensional description the bath CFT extends past $x=0$ onto the brane, where it is coupled to two-dimensional gravity induced by the bulk. Integrating out the CFT there gives minus the Liouville action; that is an alternative description of the same system, and we instead keep the CFT explicit and count its entropy once, in Eq.~\eqref{eq:branesmat}. The two-dimensional description is reliable for large $\rho_0$, where the brane approaches the asymptotic boundary; for $\rho_0$ of order one the brane gravity is strongly quantum~\cite{SuzukiTakayanagi2022}. A point at $y=\alpha$ on the brane is placed at $-\alpha$ on the line that continues the half-line. Its induced metric is
\begin{equation}
 \ell_3^2\cosh^2\rho_0\,\dd\alpha^2/\alpha^2,
\end{equation}
so a proper cutoff $\ell_3$ on the brane is the flat cutoff $\alpha/\cosh\rho_0$. For an island endpoint $Q$ at $y=\alpha$ and a bath point $b_i$,
\begin{equation}
 S_{\rm mat}(Q,b_i)=\frac c6\log\frac{(b_i+\alpha)^2\cosh\rho_0}{\epsilon\,\alpha}.
 \label{eq:branesmat}
\end{equation}
It is extremal at $\alpha=b_i$, with
\begin{equation}
 g_i=\frac c6\log\frac{2b_i}{\epsilon}+\frac c6\log(2\cosh\rho_0),
\end{equation}
the one-interval result of Ref.~\cite{SuzukiTakayanagi2022}. The generalized entropy is extremized over endpoints on the brane. In the bulk the same minimization over where a curve ends on the brane makes the curve end orthogonally, and its endpoint is a QES of the two-dimensional theory~\cite{Chen:2020uac,SuzukiTakayanagi2022}. In the BCFT description the same endpoint is a boundary condition of the bulk minimization~\cite{BasuXu:2026bcft}; the island interpretation belongs to the two-dimensional description.

\paragraph{The web rule.}
The holographic multi-entropy is
\begin{equation}
 S^{(3)}=\min_W\frac{\operatorname{Length}(W)}{4G_3},
\end{equation}
where $W$ is a web of geodesics with trivalent vertices~\cite{Gadde:2022cqi} whose legs may end on the brane and which divides the bulk into domains containing $A$, $B$ and $C$~\cite{BasuXu:2026bcft}. Since the brane carries no matter of its own, the bulk side contains only lengths.

\paragraph{Legs that end on the brane.}
In Eq.~\eqref{eq:slicing} the curves of constant $y$ are geodesics and cross every slice of constant $\rho$ orthogonally. Since $\dd s\ge\ell_3|\dd\rho|$, the shortest curve from a point at $(\rho_V,y_V)$ to the brane is the one of constant $y=y_V$, of length $\ell_3(\rho_0-\rho_V)$. For a web of fixed topology with $N_Q$ brane endpoints, the explicit $\rho_0$ dependence of the length is therefore $N_Q\ell_3\rho_0$. As long as every vertex lies in the bulk, the stationary web of that topology, its vertices and its brane endpoints are those at $\rho_0=0$, where the brane is the line $x=0$. Which topology dominates does depend on $\rho_0$: at $\mu=5$ the split web dominates at $\rho_0=0$ and the shared web at $\rho_0=1$. A geodesic from $b_i$ to the brane is the circle $y=b_i$, of regularized length
\begin{equation}
 \ell_3[\log(2b_i/\epsilon)+\rho_0].
\end{equation}

\paragraph{Shared web.}
The Y web has legs from $b_1$ and $b_2$ and one leg on the brane. At $\rho_0=0$ the stationary web has its vertex at
\begin{gather}
 x_\star=w(4w-b_1-b_2)/[2(b_1+b_2-w)],\\
 z_\star^2=w^2-x_\star^2,
\end{gather}
with $w=\sqrt{b_1b_2}$, its brane endpoint at $y=w$, and length
\begin{equation}
 \ell_3\log\frac{4L(\sqrt{b_1}+\sqrt{b_2})^2}{3\sqrt3\epsilon^2},
\end{equation}
which is $\mathcal L_\star-\ell_3\rho_0$ in Letter Eq.~(\ref{eq:branevalue}). From $\sinh\rho_V=-x_\star/z_\star$ the vertex depth is
\begin{equation}
 e^{\rho_V}=\sqrt3\,\frac{\sqrt\mu-1}{\sqrt\mu+1}.
 \label{eq:branerhoV}
\end{equation}
It depends only on $\mu$, increases with $\mu$, vanishes at $\mu=(2+\sqrt3)^2$, and tends to $\log\sqrt3$ as $\mu\to\infty$. Minimizing the length numerically over the vertex and the endpoint for $\rho_0\in\{0,0.3,\log\sqrt3,0.7,1.5,2.5,4\}$ and $\mu\in\{1.5,3,8,40,200\}$, with $b_1=1$, reproduces Letter Eq.~(\ref{eq:branevalue}) to $10^{-14}$ and the positions to $10^{-7}$ in all 32 cases whose vertex lies in the bulk. The island functional, Letter Eq.~(\ref{eq:braneisl}), follows from Eq.~\eqref{eq:branesmat} and Letter Eq.~(\ref{eq:identity}) with $s_3=(c/6)\log[8/(3\sqrt3)]$. It is minimized at $\alpha=w$, at the same endpoint as the web. The web is found without the island formula, so this agreement tests Letter Eq.~(\ref{eq:island}) in the shared partition.

\paragraph{Split web.}
The split web consists of the circles $y=b_1$ and $y=b_2$, which end on the brane, and its value is
\begin{equation}
 \frac c6\sum_i\Bigl[\log\frac{2b_i}{\epsilon}+\rho_0\Bigr].
\end{equation} It lies in the bulk for every $\mu$. On the island side the split value $g_1+g_2$ assumes the factorized matter channel of the Letter. The bulk web gives the corresponding geometric value; it does not derive that channel or its replica continuation. The holographic $S_B$ is the smaller of the semicircle of $B$, $S_{\rm mat}(B)=(c/3)\log(L/\epsilon)$, and this pair, as in the island formula.

\paragraph{The offset.}
Each brane endpoint contributes $(c/6)\rho_0$ in the bulk and $(c/6)\log(2\cosh\rho_0)$ in the island formula. With sh and sp for the shared and split partitions,
\begin{gather}
 S^{(3)}_{\rm sh,isl}-S^{(3)}_{\rm sh,bulk}=\delta,\qquad
 S^{(3)}_{\rm sp,isl}-S^{(3)}_{\rm sp,bulk}=2\delta,\nonumber\\
 \delta=\frac c6\log\bigl(1+e^{-2\rho_0}\bigr),
 \label{eq:branedelta}
\end{gather}
checked numerically to $10^{-14}$, while $S_{\rm mat}(B)$ has no endpoint and is the same in both. The offset does not depend on where the endpoints sit, so it moves no stationary point, and the shared endpoint $w$ and the order of the phases agree exactly. It does shift the split-minus-shared difference by $\delta$, and with it the transition ratios. In the large-tension limit $\rho_0\to\infty$, which is the regime where the brane-world effective theory applies, $\delta\to0$ and the island and bulk results match, values and transition ratios included; at finite $\rho_0$ they differ at $O(e^{-2\rho_0})$. If a finite term $s_{\rm ct}$ per island endpoint is kept, matching the single-interval entropy $g_i$ to the bulk fixes $s_{\rm ct}=-\delta$. The same coefficient then matches the shared and split values and both transitions, with no new three-party parameter. This is a matching condition, not a derivation of the coefficient from the induced action, and it does not establish semiclassical control at finite tension.

\paragraph{Transitions.}
Write $X=e^{\rho_0}$ for the bulk, or for the island formula with $s_{\rm ct}=-\delta$, and $X=2\cosh\rho_0$ for the island formula without it; every value above is then a function of $X$. Equating the shared value with the split one gives
\begin{equation}
 (\mu-1)(1+\sqrt \mu)^2=3\sqrt3\,\mu X,
\end{equation}
and equating the split value with $S_{\rm mat}(B)$ gives
\begin{equation}
 (\mu-1)^2=4\mu X^2,\quad\text{that is}\quad \sqrt \mu=X+\sqrt{X^2+1}.
\end{equation} At the first root $X=(\mu-1)(1+\sqrt\mu)^2/(3\sqrt3\mu)$, and $\widetilde I>0$, that is $\mu-1<2\sqrt\mu X$, becomes
\begin{equation}
 2(1+\sqrt\mu)^2>3\sqrt3\sqrt\mu,
\end{equation}
which holds for every $\mu$ since $27-24\sqrt3<0$. The first root therefore lies below the second for every $X$, and both descriptions reproduce the order of the three phases in Letter Eq.~(\ref{eq:phases}). The bulk roots are $(3.118,\,5.828)$, $(8.929,\,31.52)$ and $(49.53,\,595.7)$ at $\rho_0=0$, $1$ and $2.5$; the island-formula roots without the finite term are $(10.33,\,40.07)$ at $\rho_0=1$ and $(49.90,\,603.7)$ at $\rho_0=2.5$. These island values are formula values, not evidence of semiclassical control at finite tension.

\paragraph{Admissibility.}
A stationary web is admissible when its vertex lies in the bulk, $\rho_V<\rho_0$. Let $t=\sqrt\mu$, $X=e^{\rho_0}$ and $t_B=X+\sqrt{1+X^2}$, its value at the second bulk transition. Since $(t-1)/(t+1)$ increases with $t$, Eq.~\eqref{eq:branerhoV} gives, for $1<t\le t_B$,
\begin{equation}
 \begin{aligned}
 e^{\rho_V}&=\sqrt3\,\frac{t-1}{t+1}\le\sqrt3\,\frac{t_B-1}{t_B+1}\\
 &=\frac{\sqrt3\,X}{1+\sqrt{1+X^2}}<X=e^{\rho_0},
 \end{aligned}
 \label{eq:braneadm}
\end{equation}
where the last step uses $\sqrt3<1+\sqrt{1+X^2}$. The vertex therefore lies in the bulk up to the second bulk transition, which covers the whole range where the shared web dominates; the split web always lies in the bulk. Beyond the second root the shared web leaves the bulk for $\rho_0<\log\sqrt3$, as in Ref.~\cite{BasuXu:2026bcft}, at
\begin{equation}
 \mu=\Bigl(\frac{2+\sqrt3\cosh\rho_0}{1-\sqrt3\sinh\rho_0}\Bigr)^2,
\end{equation}
about $2.39$ times the second root at $\rho_0=0$; for $\rho_0\ge\log\sqrt3$ it never does.

\paragraph{Cross-section.}
The circle $y=w$ is orthogonal to the semicircle of $B$, since
\begin{equation}
 w^2=(b_1+b_2)^2/4-L^2/4,
\end{equation}
and to the brane, a ray from the origin. It passes through the web vertex, since $x_\star^2+z_\star^2=w^2$, and reaches the brane at $y=w$, the shared endpoint, for every $\rho_0$. This circle supports the cross-section. While the $AC$ entanglement wedge is connected, that is while $S_B=S_{\rm mat}(B)$, the cross-section is the arc of the circle between the semicircle of $B$, which it meets at $x=2b_1b_2/(b_1+b_2)$, and the brane. This holds through the first transition, after the split partition takes over, and ends at the second. With $L_{\rm EW}$ the length of the arc,
\begin{equation}
 S_R^{\rm conn}=\frac{2L_{\rm EW}}{4G_3}=\frac c3\log\frac{X(\sqrt{b_1}+\sqrt{b_2})^2}{L},
 \label{eq:braneSR}
\end{equation}
with $X=e^{\rho_0}$, which agrees with the numerical length to $10^{-15}$. Letter Eq.~(\ref{eq:SRisland}) evaluated with Eq.~\eqref{eq:branesmat} gives the same expression with $X=2\cosh\rho_0$, so where both wedges are connected the two reflected entropies differ by $2\delta$ without the finite term. After the second transition the wedge is disconnected and Eq.~\eqref{eq:braneSR} no longer applies.

\paragraph{Scope.}
The bulk side holds for every $\rho_0\ge0$. A brane that carries matter of its own leads instead to the defect extremal surface~\cite{Deng:2020ent} and its multipartite extension, defect extremal webs~\cite{BasuWenXu:DEW}.

\section{A finite-index test of the split matter channel}\label{sec:n2}
\paragraph{Matter correlator and its application.}
At $q=3$, $n=2$ the copies carry labels in $\mathbb Z_2^2=\{0,\beta,\gamma,\beta+\gamma\}$, with parties $A,B,C$ labelled $0,\beta,\gamma$. The split twists at $Q_1,b_1$ carry $\beta=(12)(34)$, and those at $Q_2,b_2$ carry $\beta+\gamma=(14)(23)$. Pairing the copies as $\{1,3\}$ and $\{2,4\}$ gives two copies of $D=C^{\otimes2}$: $\beta$ exchanges them, while $\beta+\gamma$ also swaps the two factors of $D$. The resulting cover doubles one cycle of the Lunin--Mathur torus~\cite{LuninMathur2001}. The four-twist correlator was obtained in Ref.~\cite{HTT2024}, Sec.~3.3:
\begin{equation}
 \begin{gathered}
 G_{\rm sp}(x,\bar x)=2^{-4c/3}|x(1-x)|^{-c/6}Z_C(2\tau,2\bar\tau),\\
 x=\frac{\theta_2(\tau)^4}{\theta_3(\tau)^4}.
 \end{gathered}
 \label{eq:Gsp}
\end{equation}
Two-point functions have unit normalization; $x\to0$ pairs each QES with its bath endpoint. We apply this result to the split island configuration and evaluate its vacuum contribution at the ordinary ($n\to1$) QESs, without finite-index gravitational backreaction. It is therefore a check of the matter channel, not of global saddle competition or of the continuation to $n=1$. The von Neumann result assumes a replica-symmetric family of split saddles, differentiable at $n=1$, in which the factorized matter channel dominates for $n$ near one; this check is consistent with, but does not establish, that assumption.

The limits provide normalization checks. As $x\to0$, $e^{i\pi\tau}\to x/16$ and the vacuum term gives $|x|^{-c/2}$, the factorized pair correlator. As $x\to1$, the modular-transformed vacuum gives $2^{-c}|1-x|^{-c/4}$, reproducing the squared three-twist coefficient $(C_2^{(3)})^2=2^{-c}$. For $x=\bar x$, the logarithmic vacuum-term correction divided by $c$ is
\begin{equation}
 \begin{split}
 F(x)&=-\frac43\log2-\frac16\log[x(1-x)]\\
 &\quad+\frac\pi3\frac{K(1-x)}{K(x)}+\frac12\log x\\
 &=\frac{x^2}{64}+O(x^3),
 \end{split}
 \label{eq:Fvac}
\end{equation}
where $K$ uses the elliptic parameter. Per chirality, the $x^2$ coefficient is the stress-tensor term $2h^2/c_{\rm tot}$, with $h=c/8$ and $c_{\rm tot}=4c$. The two vacuum terms cross at $2\tau=i$, giving $x_\star=12\sqrt2-16$, as in Ref.~\cite{HTT2024}.

\paragraph{Entropy bound and spectral remainder.}
For a unitary CFT with a normalizable vacuum and $0<x^\pm<1$, the rectangular-torus trace has positive terms. Its vacuum contribution therefore gives an upper bound on
\begin{equation}
 S_2^{(3)}=-\frac12\log(\mathcal Z_2/\mathcal Z_1^4).
\end{equation}
The positive identity-block corrections put this bound below the factorized entropy.

For the $c>1$ theories considered here, define
\begin{gather}
 q_\pm=\exp[-4\pi K(1-x^\pm)/K(x^\pm)],\\
 V(q)=\prod_{m=2}^{\infty}(1-q^m)^{-1},\\
 Z_{\rm vac}=(q_+q_-)^{-c/24}V(q_+)V(q_-).
\end{gather}
With $\mathcal R=Z_C/Z_{\rm vac}-1\ge0$, the exact correction to the factorized matter entropy is
\begin{align}
 \delta S_2&=\delta S_{2,\rm vac}-\tfrac12\log(1+\mathcal R),\nonumber\\
 \delta S_{2,\rm vac}&=-\frac c4[F(x^+)+F(x^-)]
 -\tfrac12\log[V(q_+)V(q_-)].\label{eq:spectralremainder}
\end{align}
A bound $\mathcal R\le\epsilon_{\rm spec}$ bounds the additional entropy error by $\frac12\log(1+\epsilon_{\rm spec})$. The size of $\mathcal R$ is set by the spectrum: extra chiral states contribute to it, and at finite $x^-$ so do light nonchiral states. For a fixed discrete spectrum without extra chiral states, $x^-\to0$ projects onto the vacuum module.

\paragraph{Evaluation at the computed QESs.}
Write $\Phi_i=2\pi\phi_r T(u_i)$ for the nonextremal horizon entropy at the two ends of the window. The vacuum-bath correlator uses outgoing $X^-$ and incoming bath-time cross ratios $x^-,x^+$. Re-solving the ordinary null equations~\eqref{eq:nullQES} reproduces the stored $g_1,g_2$ to $3\times10^{-10}$. At nine sampled points across each split window, $x^+\le0.030$ ($0.0042$) and $\log_{10}x^-\le-263$ ($-2633$) for $\kappa_1=10^{-3}$ ($10^{-4}$). Equation~\eqref{eq:spectralremainder} gives $|\delta S_{2,\rm vac}|\le7.1\times10^{-8}\Phi_2$ ($1.4\times10^{-10}\Phi_2$) at those points. These numbers give the Virasoro vacuum contribution; the full entropy adds the $\mathcal R$ term of Eq.~\eqref{eq:spectralremainder}. The one-sided bound holds for every unitary CFT with a normalizable vacuum.

\paragraph{Gravitational sector.}
The annulus cover of Appendix A requires matter stress. In the vacuum channel, the Ward-identity expansion near each cone approaches that of an isolated QES--bath pair at small cross ratios. Constructing the finite-index saddle requires solving the coupled welding equations.

\paragraph{Finite index.}
In the shared JT branch every integer $n$ gives $n$ disk fillings and a matter cover of genus $(n-1)(n-2)/2$. Conformal symmetry fixes the three-twist correlator up to $C_n^{(3)}$, so the saddle equations, $Q_3$ and $\Dq$ do not depend on its continuation; the adjacent reflected-entropy constant is fixed independently by its genus-zero cover~\cite{DF2019}. Reference~\cite{PWW2022} shows that for $n>2$ the dominant holographic saddles, including that of three contiguous intervals in vacuum AdS$_3$, break part of the $\mathbb Z_n\times\mathbb Z_n$ replica symmetry, which obstructs a naive continuation to $n=1$ and questions the replica-symmetric assumption of Ref.~\cite{Gadde:2022cqi}. Our multi-entropy statements make that assumption. In the shared phase a different continuation could change only the matter constant $s_3$, hence $\delta_{\rm J}=\tfrac12s_R-s_3$, both $O(c)$; it would not move $Q_3$ or change $\Dq$, and the Markov-gap results, which use only $s_R$, do not depend on it. The split sector and the multipartite island transitions remain conditional on the assumption. At $n=2$,
\begin{equation}
 GM^{(3)}_2=\frac12h^{(2,2)}(A{:}C)
\end{equation}
for every pure state~\cite{IizukaNishida:2025genuine,IMN2025}, and the genus-zero cover gives $C_2^{(3)}=2^{-c/2}$~\cite{Zamolodchikov1987,LuninMathur2001,HTT2024}, i.e.\ $s_3^{(2)}=(c/4)\log2$.

\section{JT extremization and the constant-bath Page curve}\label{sec:jt}
We locate each transition by comparing the full generalized entropies before expanding in the evaporation rate. The flux integrals below provide an independent leading-order prediction for the shape of the curve.

\paragraph{Ordinary and shared extrema.}
At fixed $\kappa_1$ and $S_0=0$, rescaling $c$ and $\phi_r$ together rescales every entropy and leaves the QES positions unchanged, so $c=12$ only fixes the unit of entropy.
After the joining pulse,
$f(0)=0$, $f'(0)=1$, $f''(0)=0$, and $f'=\psi^{-2}$ with $\psi''=\pi^2T^2\psi$, $\psi(0)=1$, $\psi'(0)=0$.
For a constant bath~\cite{Almheiri:2019psf},
\begin{gather}
 \{f,u\}=-2\pi^2T^2,\\
 \dot E_{\rm BH}=(\pi c/12)(T_b^2-T^2),\\
 E_{\rm BH}=\pi\phi_rT^2.
\end{gather}

In the same cutoff scheme the bath interval has entropy
\begin{equation}
 S_{\rm mat}(B)=\frac c6\log\frac{H(L)[f(u_1)-f(u_2)]}{\sqrt{f'(u_1)f'(u_2)}}.
\end{equation}
Here $H(x)=\sinh(\pi T_bx)/(\pi T_b)$ with vacuum limit $H(x)=x$, and we suppress common bath cutoff constants.
The transverse equation for the shared root can be solved as
\begin{equation}
 \begin{gathered}
 [1-\tfrac\gamma2(d_1+d_2)]\zeta^2
 +(\gamma d_1d_2-d_1-d_2)\zeta+d_1d_2=0,\\
 \zeta>\max(0,d_1,d_2).
 \end{gathered}
\end{equation}
A QES must also satisfy the remaining null stationarity equation. For an ordinary root, $\zeta=d_i/(1-\gamma d_i)$.
In the notation of Appendix D, the null stationarity equations of $G_i$ at fixed $Y$ and at fixed $X^-$ are
\begin{align}
 0&=-\frac{2\phi_r}{\zeta^2}
 +\frac c6\left(\frac1{\zeta-d_i}-\frac1\zeta\right),\nonumber\\
 0&=\phi_r\left[-2\pi^2T(Y)^2+\frac{\mathcal L_f^2}2
 +\frac{2\mathcal L_f}{\zeta}+\frac2{\zeta^2}\right]\nonumber\\
 &\quad+\frac c6\left[\partial_Y\log H(t+b_i,Y)
 +\frac{\mathcal L_f}2+\frac1\zeta\right];
 \label{eq:nullQES}
\end{align}
the shared equations sum the two endpoint equations. With $\ell=t+b_i-Y$, a constant bath and the vacuum have
\begin{equation}
 \partial_Y\log H=-\pi T_b\coth(\pi T_b\ell)\quad\text{and}\quad\partial_Y\log H=-\frac1\ell,
\end{equation}
respectively.

\paragraph{Integrated budgets.}
Without a second pulse,
\begin{equation}
 T^2(u)=T_b^2+(T_1^2-T_b^2)e^{-\gamma u}.
\end{equation}
For the cooling baths of the Letter, $0\le T_b<T_1$, the temperature stays above $T_b$ at finite times. Thus $\sigma>0$ and $\varepsilon<0$: the minimum of $F$ is at $u_1$, and $\Dq\simeq\Pprod>0$ at leading order for a nonzero window in the regime of Appendix D. This sign does not follow from Lorentzian stationarity alone.

Let
\begin{equation}
 R=\int_{u_2}^{u_1}(s_{\rm out}-s_{\rm in})\,\dd u
\end{equation}
be the net radiated entropy. With $\Delta T=T(u_2)-T(u_1)$, integration gives
\begin{align}
 R&=4\pi\phi_r\left[\Delta T-T_b\log\frac{T(u_2)+T_b}{T(u_1)+T_b}\right],\nonumber\\
 \Pprod&=\pi\phi_r\left[\Delta T-2T_b\log\frac{T(u_2)+T_b}{T(u_1)+T_b}\right].
 \label{eq:budgets}
\end{align}
These integrals also apply to heating. Since
\begin{equation}
 2\Pprod=R+S_{\rm BH}(u_1)-S_{\rm BH}(u_2),
\end{equation}
crossing $p=1/2$ requires $R$
to exceed $S_{\rm BH}(u_2)$; a hot bath cannot meet this condition, so its
genuine multi-entropy stays on the shared branch. Its plateau is half the total
entropy produced when $T_b<(1+\sqrt2)\,T(u_2)$; otherwise the endpoint comparison
in Letter Eq.~(\ref{eq:headline}) fixes it.
For a vacuum bath and $S_0=0$, $\Phi_1/\Phi_2=e^{-\gamma L/2}$, so
$GM^{(3)}/\Phi_2$ is $(1-e^{-\gamma L/2})/2$ in the shared phase and
$(3e^{-\gamma L/2}-1)/2$ in the split phase, before vanishing.
The limiting transitions are $2\log2$ and $2\log3$ in $\gamma L$.

\paragraph{Checks of the plotted branches.}
The growing-window protocol fixes $c=12$, $2\pi T_1=1$, $b_1=1$,
$\gamma u_2=1$ and advances $u_1=u_2+L$. The transitions of the vacuum
scans with $S_0=0$ are listed in Table~\ref{tab:vacscan}.
\begin{table*}
\caption{Transitions of the vacuum growing-window scans with $S_0=0$ and the largest deviations from the leading curve.}\label{tab:vacscan}
\centering
\begin{tabular}{ccccc}
\toprule
$\kappa_1$ & $\gamma L_{\rm turn}$ & $\gamma L_{B}$ & vacuum deviation & all-bath deviation\\
\midrule
$10^{-3}$ & 1.389515 & 2.203233 & $1.5\times10^{-3}$ & $2.1\times10^{-3}$\\
$10^{-4}$ & 1.386352 & 2.197282 & $5.2\times10^{-5}$ & $2.0\times10^{-4}$\\
leading & $2\log2=1.386294$ & $2\log3=2.197225$ & -- & --\\
\bottomrule
\end{tabular}
\end{table*}
A deviation is $\max|\GMc_{\rm exact}-\GMc_{\rm leading}|/S_{\rm BH}(u_2)$
over a scan, with $\GMc_{\rm leading}$ from Letter Eq.~(\ref{eq:pagecurve}).
The vacuum column uses the same $S_0=0$ scans as the transitions; the last
column is the maximum over all constant-bath scans at that $\kappa_1$, reached at
$T_b/T_1=0.15$ and $0.1$, respectively. In nine growing-window scans $\Dq$ increases over the range where $S_B=S_{\rm mat}(B)$. In the most adiabatic scans of each protocol, $2\Dq/\int\sigma$ is
$0.982$--$0.997$ for cold baths in the scaling protocol at $\kappa_1=3\times10^{-5}$ and $0.998$--$1.001$ for
growing windows at $\kappa_1=10^{-4}$ with $\gamma L\ge0.5$ and $S_B=S_{\rm mat}(B)$. At thermal balance $\sigma=0$
while the static cost $\Dq$ of Appendix B remains, so the approach to equilibrium is nonuniform.

\paragraph{Cold constant baths in Fig.~\ref{fig:pagecurve}.}
The cold-bath points in Letter Fig.~\ref{fig:pagecurve} come from growing-window scans at $\kappa_1=10^{-4}$, plotted against $p=\Pprod/S_{\rm BH}(u_1)$ with $\Pprod$ from Eq.~(\ref{eq:budgets}). Their transitions are listed in Table~\ref{tab:coldscan}.
\begin{table*}
\caption{Transitions of the cold-bath growing-window scans at $\kappa_1=10^{-4}$.}\label{tab:coldscan}
\centering
\begin{tabular}{ccccc}
\toprule
$T_b/T_1$ & $\gamma L_{\rm turn}$ & $\gamma L_{B}$ & $p$ at the transitions & deviation\\
\midrule
$0.05$ & 1.669898 (1.670401) & 2.692168 (2.692176) & 0.4998, 1.0000 & $1.3\times10^{-4}$\\
$0.1$ & 2.153552 (2.154294) & 4.045366 (4.042932) & 0.4998, 1.0005 & $2.0\times10^{-4}$\\
\bottomrule
\end{tabular}
\end{table*}
The values in parentheses are the leading predictions.
As $L\to\infty$, $T(u_1)\to T_b$ and $p$ approaches a finite limit, $3.69$ and $1.29$ for these two baths at $\gamma u_2=1$. At leading order the curve turns over only for $T_b/T_1<0.1671$ and reaches $p=1$ only for $T_b/T_1<0.1159$. At $T_b/T_1=0.15$, for example, $p$ stays below $0.62$ and $\GMc$ levels off on the split branch, near $0.38\,S_{\rm BH}(u_1)$.

\section{Vacuum Page curve in RST gravity}\label{sec:rst}
Use the large-$N$ RST conventions of Refs.~\cite{RST1992,HSS2020}, with
entropies in units $N/6$ and $2\pi T=1$.
Write $x_Q^+=e^{s_Q}$, $y_Q=-x_Q^-$, with the shock at $x^+=1$.
For the vacuum bath,
\begin{equation}
 \Omega=x^+(y-M)+M-\tfrac14\log(4x^+y),
\end{equation}
and the incoming vacuum coordinate
is $W(s)=s$. The generalized functional used in the comparison is
\begin{equation}
 \begin{split}
 G_b={}&\Omega(Q)-\tfrac14+\log(v_b-s_Q)\\
 &+\log\log\frac{y_b}{y_Q}+\tfrac12\log(x_Q^+y_Q)+c_b,
 \end{split}
 \label{eq:RSTfunctional}
\end{equation}
where $u_b=t-b$, $v_b=t+b$, $y_b=M+e^{-u_b}$ and $c_b$ is the common
bath-endpoint term. Such terms have the same total weight in all compared
branches and cancel from the genuine combination. The shared functional averages the matter terms with one gravitational term; both null equations are solved in stable near-horizon variables.

At leading order $S_{\rm BH}(u)=M-u/4$, $\sigma=1/4$ and $\Pprod=L/8$.
The compared shared and split genuine branches are
\begin{equation}
 G_{\rm sh}=L/8+s_3,\qquad G_{\rm sp}=S_{\rm BH}(u_2)-3L/8,
\end{equation}
where $s_3$ is subextensive. At leading order the curve turns over at
$L=2S_{\rm BH}(u_2)$ and reaches zero at $L=8S_{\rm BH}(u_2)/3$.
The shared-branch constant shifts the crossing to $L=2[S_{\rm BH}(u_2)-s_3]$.
Since
\begin{equation}
 |\min(x+s_3,y)-\min(x,y)|\le |s_3|,
\end{equation}
this $O(c)$ shift leaves the leading curve unchanged for $S_{\rm BH}\gg c$.

In the RST evaluations, $u_2=2M$ is after the ordinary Page time $4M/3$,
$b_1=10$, and 27 windows have $L/S_{\rm BH}(u_2)=0.1$--$2.72$ at each mass.
Both ordinary islands are favored. With the holographic value $s_3=\tfrac32\log(4/3)$ in these units, the results are
\begin{center}
\begin{tabular}{cccc}
\toprule
$M$ & $L_{\rm turn}/S_{\rm BH}(u_2)$ & $L_B/S_{\rm BH}(u_2)$ & maximum scaled error\\
\midrule
$10^3$ & 1.9984 & 2.6640 & $1.0\times10^{-3}$\\
$10^4$ & 1.9996 & 2.6661 & $2.2\times10^{-4}$\\
\bottomrule
\end{tabular}
\end{center}
Errors are relative to the leading tent curve and divided by $S_{\rm BH}(u_2)$.
Letter Fig.~\ref{fig:pagecurve} shows the $M=10^4$ points on the leading-order rescaled curve
\begin{equation}
 \GMc/S_{\rm BH}(u_1)\simeq\max\{0,\min[p,1-p]\},
\end{equation}
with $p=\Pprod/S_{\rm BH}(u_1)$, which follows from Letter Eq.~(\ref{eq:pagecurve}). For the JT vacuum bath $T^2$ decays exactly
exponentially, so $S_{\rm BH}(u_1)=\Phi_2e^{-\gamma L/2}$ and $p=(e^{\gamma L/2}-1)/2$; the JT transitions $\gamma L=2\log2$ and
$2\log3$ are $p=1/2$ and $p=1$. RST has free-field matter. These evaluations apply the compared shared and split sectors, with the
holographic constant, to RST entropies. They test the leading-order accounting of Letter Eq.~(\ref{eq:pagecurve}), in which such
constants drop out, but not whether the free-field matter channels are those assumed.

\section{What a random state predicts from the entropy inputs}\label{sec:random}
\paragraph{Haar states.}
Take a Haar-random pure state on $A,B,C$ whose log dimensions equal given entropies $S_A,S_B,S_C$ obeying the
triangle inequalities of a pure state. At leading order its subsystem entropies are these values. While
$S_B<S_A+S_C$, i.e.\ $I(A{:}C)>0$, the entanglement wedge of $AC$ is connected and the reflected entropy is twice the
minimal cross-section, the smaller of the $A$ and $C$ legs~\cite{AFLR2021rtn,AFLR2022}:
\begin{equation}
 \begin{gathered}
 S_R(A{:}C)=2\min(S_A,S_C),\\
 h(A{:}C)=S_B-|S_A-S_C|=\min\{I(A{:}B),I(B{:}C)\},
 \end{gathered}
\end{equation}
up to corrections near the transitions. Its multi-entropy is the sum of the two smallest entropies~\cite{Iizuka:2024bhmulti},
so
\begin{equation}
 \begin{split}
 \GMc&=\tfrac12\min\{I(A{:}B),I(B{:}C),I(A{:}C)\}\\
 &=\tfrac12\min\{h,I(A{:}C)\}.
 \end{split}
\end{equation}
At the kink $S_A=S_C$ of $h$ the leading formula receives subextensive corrections.

\paragraph{Dressing.}
As in the Letter, take $B=B_0B_{\rm in}$ and $C=C_0C_{\rm in}$, with
\[
 |\Psi\rangle=|\psi\rangle_{AB_0C_0}\otimes|\Phi\rangle_{B_{\rm in}C_{\rm in}}.
\]
The Haar state $|\psi\rangle$ has log dimensions $S_A,S_B-s,S_C-s$. The independent pairs in $|\Phi\rangle$ add $s$ to each of $S_B,S_C$ and $2s$ to $I(B{:}C)$, leaving $I(A{:}B)$ and $I(A{:}C)$ unchanged. The canonical purification of $\rho_{AC_0}\otimes\rho_{C_{\rm in}}$ factorizes, so the pairs do not change $S_R(A{:}C)$ or $h(A{:}C)$. They also contribute zero genuine multi-entropy. Thus at leading order
\begin{equation}
 \GMc_{\rm rand}\simeq\tfrac12\min\{h_{\rm rand},I(A{:}C)\},
\end{equation}
with the subtraction $2s$ in Letter Eq.~(\ref{eq:hrand}).

We set $s=S_{\rm in}(B)=(\pi c/6)T_b L$. In vacuum the three subsystem entropies suffice. At finite temperature the incoming entropy is an additional input. The pairs model that flux at coarse-grained order; we do not assume that the continuum bath factorizes exactly.

\paragraph{Domain of the dressed ensemble.}
The dressed state exists only if its core entropies $(S_A,S_B-s,S_C-s)$ are nonnegative and obey the pure-state
triangle inequalities. Since $I(A{:}B)$ and $I(A{:}C)$ are unchanged by the pairs, this adds the condition
$I(B{:}C)\ge2S_{\rm in}(B)$, which positivity of the full mutual informations does not imply. Outside this domain
Letter Eq.~(\ref{eq:hrand}) is a formal continuation, not the Markov gap of a state with the four prescribed
entropies, and clipping it at zero would not restore them. Every comparison with $h_{\rm rand}$ in the Letter uses windows inside the domain.

\paragraph{Endpoint values.}
While $B$ has no ordinary island and the ordinary QESs of $A,C$ remain on their endpoint branches, Appendix D gives
\[
 \begin{gathered}
 I(A{:}B)\simeq F(u_1)=\int_{u_2}^{u_1}\sigma\,\dd u,\\
 I(B{:}C)-2S_{\rm in}(B)\simeq F(u_2)=\int_{u_2}^{u_1}\nu\,\dd u.
 \end{gathered}
\]
For unperturbed cooling, $F$ decreases. Thus
\begin{gather}
 h_{\rm rand}\simeq F(u_1)=2\Pprod,\\
 I(A{:}C)\simeq2[S_{\rm BH}(u_1)-\Pprod].
\end{gather}
The dressed ensemble reproduces the leading curve in Letter Eq.~(\ref{eq:pagecurve}), including its turnover if $p$ crosses $1/2$. The island prescription identifies this turnover with the onset of the split partition. Once $B$ acquires its ordinary island, $I(A{:}C)=0$ at this order and the genuine multi-entropy vanishes. The endpoint formulas above are no longer needed there. For the numerical comparisons we use the selected island entropies, not their flux approximations.

\paragraph{Equal-budget ordering example.}
For $0\le y\le L$, take $\sigma_\pm=s\pm a(2y/L-1)$ and $\nu_\pm=s\mp a(2y/L-1)$, with $0<a<s$. All rates are positive and both histories have $\int\sigma_\pm=\int\nu_\pm=sL$. Direct integration gives
\begin{equation}
 \begin{gathered}
 F_\pm(y)=sL\pm2a(y^2/L-y),\\
 \min F_+=sL-aL/2,\qquad \min F_-=sL.
 \end{gathered}
\end{equation}
This analytic example shows that the endpoint budgets do not fix $\min F$. In gravity an infalling diary produces such a minimum (Sec.~\ref{sec:diary}).

\paragraph{Exact and leading-order statements.}
For any integrable rates the identity $F(Y)=F(u_2)+2E(Y)$ implies
\[
 \begin{split}
 &\min\{F(u_1),F(u_2)\}-\min F\\
 &\quad=2[\min\{0,E(u_1)\}-\min E]\ge0.
 \end{split}
\]
This difference is positive precisely when $E$ falls below both endpoints. For continuous $\varepsilon$ with a single sign change, a change from negative to positive produces such a minimum; the reverse produces a maximum. For an ideal shock one compares the one-sided values of $E$ instead. If $\sigma\ge0$ and $\nu>0$, $\min F=0$ requires $\sigma=0$ almost everywhere, i.e.\ thermal balance for a constant bath.

Identifying the left side with $h_{\rm rand}-2\Dq$ requires the endpoint branches above and the leading-order surface costs. In the shared phase this gives Letter Eq.~(\ref{eq:bound}) and, dropping $s_3$ and subleading terms,
\begin{equation}
 \GMc\lesssim\tfrac12\min\{h_{\rm rand},I(A{:}C)\}.
\end{equation}
The sign need not persist at finite $\kappa_1$. Appendix D controls the constant-bath late-end branch up to $O(c\ell_\kappa)+O(c\bar\kappa\lambda)$, not an arbitrary interior minimum. If an ordinary surface stays behind infalling matter, the two entropy inputs and the shared cost must all be corrected as in Appendix E, Eq.~(\ref{eq:boundgen}).

\section{A diary in an old black hole}\label{sec:diary}
This section gives the calculations behind Letter Fig.~\ref{fig:diary} and Eqs.~(\ref{eq:diary}) and (\ref{eq:memory}). Appendix E derives both at leading order.

\paragraph{JT histories.}
We use the joining model of Sec.~\ref{sec:jt} with $c=12$, $2\pi T_1=1$, $S_0=0$, $b_1=1$ and $\kappa_1=\gamma=10^{-4}$, and fix the early edge of the window at $u_2=10^4$ ($\gamma u_2=1$). At the Page time of the undisturbed hole, $\gamma u=2\log(3/2)=0.81$, so the hole is old when the window opens. For a pure diary the shock at $u_s$ multiplies $T^2$ by $(1+f)^2$ without changing the incoming bath state or $S_{\rm in}(B)$. The horizon entropy jumps by $J=fS_{\rm BH}(u_s^-)$. The window end is $u_1=u_s+d$, and $d$ is the variable of Letter Fig.~\ref{fig:diary}(a). For every window we solve both null stationarity equations, Eq.~\eqref{eq:nullQES}, of the exact generalized entropy of Letter Eq.~(\ref{eq:exactG}), with the background integrated piecewise across the shock. With $k=2\pi T(u_1)$ and $\ell=[12\log(1/\kappa_1)+20]/k$, we scan the infalling time $Y$ of the trial surface in steps of $0.1/k$ over $[\min(u_1,u_s)-\ell,u_1]$ for $A$, $[u_2-\ell,u_2]$ for $C$ and $[u_2-\ell,u_1]$ for the shared partition, keep every stationary point, polish it, and select the lowest. Table~\ref{tab:histories} lists the four histories computed.
\begin{table*}
\caption{Exact diary histories in JT gravity, with leading-order values in brackets.}\label{tab:histories}
\centering\small\setlength{\tabcolsep}{3.5pt}
\begin{tabular}{lcccccc}
\toprule
history & $\gamma u_s$ & $r$ & $t_{P'}-u_s$ & $t_R-u_s$ & ratio & $D_{\rm peak}$\\
\midrule
vacuum, $f=0.1$ & $1.2$ & $2$ & $612.485(3)$ [$615.4$] & $1893.718(3)$ [$1906.2$] & $3.092$ [$3.097$] & $735.1$ [$731.7$]\\
vacuum, $f=0.3$ & $1.4$ & $2$ & $1596(5)$ [$1601$] & $5224(5)$ [$5247$] & $3.27$ [$3.28$] & $1987.0$ [$1986.3$]\\
$T_b=0.3T_1$, $f=0.1$ & $1.2$ & $1.17$ & $500.3(16)$ [$495.6$] & $1091.8(11)$ [$1086.1$] & $2.18$ [$2.19$] & $654.6$ [$651.5$]\\
vacuum, $f=0.1$, $S_{\rm d}=200$ & $1.2$ & $2$ & $387.2(2)$ [$389.0$] & $1180.0(2)$ [$1190.3$] & $3.05$ [$3.06$] & $469.8$ [$465.1$]\\
\bottomrule
\end{tabular}
\end{table*}
Brackets give the leading-order values from Letter Eq.~(\ref{eq:diary}) evaluated on the exact background, and parentheses the half-width of the final bisection interval. The leading-order ratio for a finite JT diary in vacuum is $\log(1+f)/\log[(1+f)/(1+2f/3)]$, which tends to $3=1+r$ as $f\to0$. The constant bath has $r=2T^2/(T^2+2TT_b-T_b^2)$, which is $1.177$ just after the diary and $1.170$ at $t_{P'}$. For the pure vacuum diary with $f=0.1$, the surface of $A$ initially sits $10.6$ and the shared surface $12.7$ before it, about a scrambling time; at $t_{P'}$ and $t_R$ they jump to about $15$ before $u_1$. After $t_R$ the difference $h_{\rm rand}-2\Dq$ levels off at $7.7$, an order-$c$ remainder of the kind discussed in Sec.~\ref{sec:random}. For the three pure JT diaries, the sampled minima of
\begin{equation}
 \widetilde I-2K=2(S_{\rm sp}^{(3)}-S_{\rm sh}^{(3)})
\end{equation}
are $7198.0$, $1426.1$ and $10628.7$ in table order. The shared partition therefore wins throughout these scans. The pre-diary budget $-E(u_s^-)=S_{\rm BH}(u_2)-S_{\rm BH}(u_s^-)=577.2$ exceeds $D_{\rm peak}/2$ for $f=0.1$, so the third entry of Letter Eq.~(\ref{eq:diary}) does not bind. For $f=0.3$ the budget is $1099.5$ against $D_{\rm peak}/2=993$, so the margin is smaller but still positive.

\paragraph{An entangled diary.}
The last row of the table gives the diary entropy $S_{\rm d}=200$, purified by a reference that we assign to $C$. At fixed energy the shock still adds $J$ to the horizon entropy, but a surface before the shock now costs an additional $S_{\rm d}$ in matter entropy. Thus the jump in $E$ is $J-S_{\rm d}$, not $J$. This subtraction accounts for the diary once; $S_{\rm in}(B)$ counts only the bath pairs. For $u_2<u_s<u_1$ the early endpoint of $C$ contains the reference but not the diary, so the reference entropy enters its background value in Letter Eq.~(\ref{eq:leadingS}) before the displacement cost $\chi$ is subtracted:
\begin{gather}
 S_C^{\rm end}\simeq S_{\rm BH}(u_2)+\int_{u_2}^{u_1}s_{\rm in}\,\dd u+S_{\rm in}(B)+S_{\rm d},\\
 S_C\simeq S_C^{\rm end}-\chi.
\end{gather}
In vacuum $S_C^{\rm end}\simeq S_{\rm BH}(u_2)+S_{\rm d}$ at leading order. The jump $J-S_{\rm d}$ of $E$ already carries the resulting $-S_{\rm d}$ in $I(A{:}B)$.

Write $S_-=S_{\rm BH}(u_s^-)$ and
\begin{equation}
 O_s=\int_{u_s}^{u_1}s_{\rm out}\,\dd u.
\end{equation}
In vacuum
\begin{equation}
 X=E(u_1)-E(u_s^-)=S_{\rm BH}(u_1)-S_--S_{\rm d}.
\end{equation}
Comparing the late candidate with the one just before the diary gives $X-O_s$ for $G_1$ and $X+O_s$ for $G_2$. The outgoing terms cancel in the shared sum. Hence the ordinary and shared crossings obey, respectively,
\[
 \begin{gathered}
 S_{\rm BH}(t_{P'})=S_-+S_{\rm d}+\int_{u_s}^{t_{P'}}s_{\rm out}\,\dd u,\\
 S_{\rm BH}(t_R)=S_-+S_{\rm d}.
 \end{gathered}
\]
These are leading-order conditions for $J>S_{\rm d}$. The last row uses the independent solver below with the same bisection. Letter Eq.~(\ref{eq:memory}) takes the fluxes to be nearly constant over both delays and neglects scrambling-time corrections. A sufficient hierarchy is $t_{\rm scr}\ll t_{P'}-u_s<t_R-u_s\ll t_{\rm evap}$; taking $J-S_{\rm d}\to0$ at fixed semiclassical parameters would violate the first inequality. In the small-diary limit Letter Eq.~(\ref{eq:memory}) leaves the ratio unchanged and reduces $D_{\rm peak}$ by the factor $(J-S_{\rm d})/J$. The brackets in the table retain the temperature variation for a finite diary. Here $D_{\rm peak}$ is the value at $t_{P'}+0.5$. There the surface of $A$ has already jumped to about $15$ before $u_1$, the shared surface still sits $12.7$ before the diary, and $I(A{:}C)=10799$.

\paragraph{Ownership of the diary and the genuine multi-entropy.}
In the shared partition the multipartite islands are separated by $Q_3$: $I_C^{(3)}$ is the region behind it and $I_A^{(3)}$ the region between it and the boundary. For a sharp shock, the diary follows the ingoing ray $X^+=f(u_s)$ (Appendix D). On a spacelike slice through $Q_3$, the ray intersects $I_A^{(3)}$ if $Y_3<u_s$ and $I_C^{(3)}$ if $Y_3>u_s$. This assignment does not imply that either party can decode the diary alone. For an entangled diary, $BC$ includes the purifying reference. For the pure vacuum diary with $f=0.1$, the shared surface stays $12.7$ before the shock until $t_R$. The ordinary surface of $A$ leaves the diary at $t_{P'}$, so from then on the diary lies in the entanglement wedge of $BC$. After $t_R$ the shared surface lies about $15$ before $u_1$ and the diary lies in $I_C^{(3)}$, although the ordinary island of $C$, which ends near $u_2$, never contains it. Throughout this scan $\GMc=s_3+\Dq$ with $s_3=0.863$ for $c=12$. It equals $289.1$ (to $0.2$) until $t_{P'}$, grows to $890.7$ at $u_1-u_s=2300$, and its growth rate drops from $0.4125$ to $0.1373$ across $t_R$, a factor $3.005$, while the growth rates of $S_A$, $S_B$ and $S_C$ are continuous there ($-0.2745$, $0.5497$ and $0.0005$). At leading order these rates are $\nu/2$ and $\sigma/2$ (Appendix E), and their ratio $(r+1)/(r-1)$ equals $3$ in two-dimensional vacuum.

\paragraph{The best split of the recent radiation.}
For a cut $u_2\le u\le u_1$ let $B_+(u)$ be the part of $B$ emitted after $u$ and $B_-(u)$ the rest, so that $S(AB_+(u))=S(CB_-(u))$. Define the dressed split entropy
\[
 \widetilde K(u)=S(AB_+(u))-S_{\rm in}(B_+(u)),
\]
which removes the in-flight thermal pairs of $B_+(u)$ in the same way as $h_{\rm rand}$ does for $B$; in vacuum $S_{\rm in}$ is only a subleading logarithm. The trivial cuts give
\begin{equation}
 \widetilde K(u_1)=S_A,\qquad \widetilde K(u_2)=S_C-S_{\rm in}(B).
\end{equation}
Under the assumptions of Appendix E,
\begin{equation}
 \tfrac12D\simeq\min\{\widetilde K(u_1),\widetilde K(u_2)\}-\min_{u_2\le u\le u_1}\widetilde K(u).
 \label{eq:bestsplit}
\end{equation}
Since
\begin{equation}
 h_{\rm rand}+I(A{:}C)=2\min\{\widetilde K(u_1),\widetilde K(u_2)\},
\end{equation}
this is equivalent to
\begin{equation}
 S_R(A{:}C)\simeq s_R+2\min_u\widetilde K(u).
\end{equation}
A single random state can only give all of $B$ to $C$ ($u=u_1$) or all of $B$ to $A$ ($u=u_2$); the gravitational reflected entropy splits $B$ at the best place. In vacuum this is a time-resolved analogue of the conjectured relation between the entanglement wedge cross-section and the entanglement of purification~\cite{TakayanagiUmemoto2018,Nguyen2018EP}; here the optimization runs only over temporal splits of the physical purifier $B$. The chain of random tensors below realizes the same minimization.

\emph{Derivation.} The region $AB_+(u)$ has the endpoint candidate $S_{\rm BH}(u)+2\int_u^{u_1}s_{\rm in}\,\dd u'$, counting the incoming modes absorbed after $u$ and those still in flight in $B_+(u)$, and moving its surface back to $Y$ costs $\int_Y^u\nu\,\dd u'$. With $\nu=s_{\rm out}-\varepsilon$ and $\varepsilon=\dot S_{\rm BH}-s_{\rm in}$ this gives
\begin{equation}
 \widetilde K(u)={\rm const}+\hat E(u),
\end{equation}
with $\hat E$ of Appendix E; for an entangled diary a region that contains the diary but not its reference gains $S_{\rm d}$, which matches the jump $J-S_{\rm d}$ of $E$. Because $O(Y,u)\ge0$ grows with $u$,
\begin{equation}
 \hat E(u)\ge\min\{\hat E(u_2),\min_{[u_2,u]}E\}\ge M,
\end{equation}
while $\hat E\le E$ gives $\hat E\le M$ at $u_2$ or at the minimum of $E$. Hence the minimum of $\hat E$ over the window is $M$, and Letter Eq.~(\ref{eq:boundgen}) gives Eq.~\eqref{eq:bestsplit}. The argument uses neither a single diary nor $S_{\rm d}=0$. If $M=\min_{[u_2,u_1]}E$, any minimizer of $E$ in the window, the retarded-time image of $Q_3$, is an optimal cut; if $\hat E(u_2)<\min_{[u_2,u_1]}E$, the early endpoint $u_2$ is optimal instead. For a single sharp diary the best cut is $u_s^-$ until $t_R$, where it ties with $u_1$ at leading order; afterwards the trivial cut $u=u_1$ wins and $D$ vanishes at this order.

\emph{Coherent information.} Write $B_\pm=B_\pm(u)$ and reserve $I(X\rangle Y)=S(Y)-S(XY)$ for the ordinary coherent information. Equation~\eqref{eq:bestsplit} reads
\begin{equation}
 \tfrac12D\simeq\min\bigl\{\max_uI_{\rm dr}(B_+\rangle A),\ \max_uI_{\rm dr}(B_-\rangle C)\bigr\},
\end{equation}
with the dressed coherent informations
\begin{gather}
 I_{\rm dr}(B_+\rangle A)=S_A-\widetilde K(u),\\
 I_{\rm dr}(B_-\rangle C)=\widetilde K(u_2)-\widetilde K(u).
\end{gather}
The dressing shifts the two in opposite directions,
\begin{gather}
 I_{\rm dr}(B_+\rangle A)=I(B_+\rangle A)+S_{\rm in}(B_+),\\
 I_{\rm dr}(B_-\rangle C)=I(B_-\rangle C)-[S_{\rm in}(B)-S_{\rm in}(B_+)];
\end{gather}
if the incoming entropy is additive, the bracket equals $S_{\rm in}(B_-)$. In vacuum both shifts are subleading, so at leading order these are the ordinary coherent informations, which lower-bound the entanglement distillable with one-way communication from the radiation segment to $A$ or $C$~\cite{DevetakWinter2005}. In a thermal bath that bound applies to the ordinary coherent information, so reading the larger dressed value on the $A$ side relies on the independent-pairs model of Sec.~\ref{sec:random}. The $A$ side alone suffices only when it sets $h_{\rm rand}$; for a single diary this is the condition that the third entry of Letter Eq.~(\ref{eq:diary}) does not bind. Given $S_{\rm in}(B_+(u))$, scanning $S(AB_+(u))$ over all cuts determines $D$ at leading order for each window. For a single diary, repeating the scan as $u_1$ increases locates $t_R$, where the late endpoint becomes optimal; $S_A$, $S_B$ and $S_C$ alone do not locate this switch.

\emph{Exact check.} With the solver of this section we computed $S(AB_+(u))$ from the full generalized entropies on about 45 cuts per window, refined near each diary, and evaluated the right side of Eq.~\eqref{eq:bestsplit}. Both the exact $D$ and the prediction use the finite-interval incoming entropy of a segment of length $\ell$, $(c/6)\log[\sinh(\pi T_b\ell)/(\pi T_b)]$, or $(c/6)\log\ell$ in vacuum, set to zero for the empty segment. Its extensive part is the $\pi cT_b\ell/6$ of Sec.~\ref{sec:random}; the two prescriptions differ by $O(c\log\ell)$. The binding case puts the diary $150$ after $u_2$; the two-diary history has diaries raising $T$ by $10\%$ at $u=11500$ and $12500$, with $u_1-u_s$ measured from the second. Table~\ref{tab:bestcut} lists the results.
\begin{table}[t]
\caption{Exact $D$ against the best-split prediction, Eq.~\eqref{eq:bestsplit}; the last column gives the best cut.}\label{tab:bestcut}
\centering\footnotesize\setlength{\tabcolsep}{3pt}
\begin{tabular}{lrrrr}
\toprule
history & $u_1-u_s$ & $D_{\rm JT}$ & $D_{\rm pred}$ & cut$\,-\,u_s$\\
\midrule
vacuum, $f=0.1$ & $300$ & $366.6$ & $371.5$ & $5$\\
 & $1000$ & $510.8$ & $518.5$ & $5$\\
 & $1500$ & $226.4$ & $235.1$ & $5$\\
 & $2300$ & $7.7$ & $0$ & $u_1-u_s$\\
vacuum, $f=0.3$ & $1000$ & $1270.6$ & $1278.2$ & $1$\\
 & $3000$ & $1180.1$ & $1190.1$ & $1$\\
 & $5600$ & $8.1$ & $0$ & $u_1-u_s$\\
$T_b=0.3T_1$, $f=0.1$ & $300$ & $393.2$ & $392.0$ & $5$\\
 & $700$ & $433.3$ & $432.1$ & $5$\\
 & $1300$ & $3.5$ & $0$ & $u_1-u_s$\\
binding third entry & $300$ & $85.8$ & $91.8$ & $4$\\
 & $1000$ & $83.2$ & $91.6$ & $5$\\
 & $2000$ & $7.3$ & $0$ & $u_1-u_s$\\
two diaries & $-300$ & $702.2$ & $709.2$ & $-995$\\
 & $400$ & $869.0$ & $877.5$ & $-995$\\
 & $1500$ & $762.9$ & $772.8$ & $-995$\\
 & $2600$ & $119.2$ & $130.0$ & $-995$\\
\bottomrule
\end{tabular}
\end{table}
Here $D_{\rm JT}$ is the exact $D$, and $D_{\rm pred}$ is twice the right side of Eq.~\eqref{eq:bestsplit}, evaluated on the sampled cuts including both endpoints. The differences, $1$ to $11$, are of the same order-$c$ size as the remainder $D\simeq7.7$ after $t_R$ discussed below. The scan at fixed $c=12$ does not test how they scale. In the binding case the $A$ side alone would give $406$ and $567$, and at $u_1-u_s=400$ of the two-diary history the $C$ side also binds. Without the in-flight subtraction the bath values would be $210$ and $10$.

\paragraph{A chain of random tensors.}
Replace the single Haar block by a chain with bond log dimensions $S_{\rm BH}(u)$. Each step $\delta u$ emits a leg of entropy $s_{\rm out}\delta u$ and absorbs a leg of entropy $s_{\rm in}\delta u$ purified in $C$. In the large-bond limit the reflected entropy is twice the entanglement wedge cross-section~\cite{AFLR2021rtn,AFLR2026rtn4}. Consider single-bond cuts in the connected sector with $S_B=S_{\rm mat}(B)$. Moving the late cut back one step replaces the horizon weight by its earlier value and crosses both legs, at cost $\nu\delta u$. Moving the early cut forward adds the horizon change and the outgoing leg but removes the incoming leg, at cost $\sigma\delta u$.

With both ordinary cuts at the endpoints, a common cut at $Y$ therefore has excess weight $F(Y)$ in the sum of the two cut costs. The sum counts each leg of $B$ once and the separating cut twice. Subtracting $S_B$ leaves twice the cross-section; subtracting $I(A{:}C)$ as well removes the two ordinary cut weights. If the ordinary cuts move, the reference weights decrease by $\alpha$ and $\chi$. Minimizing the common cost and subtracting the selected weights as in Appendix E gives, for the same allowed cuts,
\[
 h_{\rm chain}\simeq F(u_2)+2M+\alpha+\chi\simeq2\Dq.
\]
For a single pure diary with $u_2<u_s<u_1$, before $t_{P'}$, $M=E(u_s^-)$, $\chi=0$ and $\alpha=X-O_s$. This last term cancels the change of $F(u_2)$ as $u_1$ advances. Only after $t_{P'}$ does $\alpha$ vanish. Thus
\begin{equation}
 h_{\rm rand}-h_{\rm chain}\simeq D
\end{equation}
reproduces the rising as well as the falling part of Letter Eq.~(\ref{eq:diary}) under these cut assumptions. A single random state has no corresponding choice of an intermediate bond.

\paragraph{A four-dimensional estimate of $r$.}
In vacuum
\begin{equation}
 r=s_{\rm out}/|\dot S_{\rm BH}|
\end{equation}
is the ratio of the entropy radiated to the horizon entropy lost~\cite{Zurek1982,Page1983}. For a Schwarzschild hole of mass $M$ we solve the Regge--Wheeler equation
\begin{gather}
 \dd^2\psi/\dd r_*^2+[\omega^2-V_{s\ell}]\psi=0,\\
 \begin{split}
 V_{s\ell}={}&(1-2M/r)\\
 &\times[\ell(\ell+1)/r^2+2(1-s^2)M/r^3],
 \end{split}
\end{gather}
with a purely ingoing wave at the horizon, for spin $s=1$ (photons) and $s=2$ (gravitons, whose axial and polar parts have equal transmission), $\ell\le10$ and $0.002\le M\omega\le1$. The Wronskian is conserved to $2\times10^{-10}$ and the largest $\ell$ carries less than $10^{-21}$ of the power. A mode of transmission $\Gamma_{s\ell}(\omega)$ carries mean occupation $N=\Gamma_{s\ell}/(e^{\omega/T}-1)$ and entropy $(N+1)\log(N+1)-N\log N$, with two polarizations and $2\ell+1$ azimuthal states, while $\dot S_{\rm BH}=\dot M/T$. Per species this gives $r=1.500$ for photons and $1.348$ for gravitons ($1.854$ for a minimally coupled scalar); photons carry $89.8\%$ of the power, and the combined value is $r=1.4847$, in agreement with Ref.~\cite{Page2013}. Letter Eq.~(\ref{eq:memory}) then gives $t_R-u_s=2.48\,(t_{P'}-u_s)$, $D_{\rm peak}=1.19\,(J-S_{\rm d})$, and a drop of the growth rate of $\GMc$ by $5.1$ at $t_R$. This uses the two-dimensional relation between the extremality costs and the fluxes, Letter Eq.~(\ref{eq:rates}), with $s_{\rm out}$ the radiated entropy flux; a four-dimensional island calculation that tests this identification is not attempted here.

\paragraph{Figure normalization and cutoff dependence.}
Letter Fig.~\ref{fig:diary}(a) plots a shifted benchmark, not the unshifted leading-order Haar value. Since $\delta_{\rm J}+s_3=s_R/2$, the vertical separation at the sampled points is
\[
 \left(\tfrac12 h_{\rm rand}-\delta_{\rm J}\right)-(s_3+\Dq)=\tfrac12(D-s_R).
\]
It differs from $D/2$ by $s_R/2=2\log2$ for $c=12$. Panel (b) uses $D$ itself before rescaling. The full interval entropy $S_B=S_{\rm mat}(B)$ includes short-distance contributions at the bath endpoints, whereas $S_{\rm in}(B)$ counts only the incoming modes: its extensive thermal term is $\pi cT_b L/6$, and the exact computations use the finite-interval form given with the best-split check. This distinction permits a cutoff-dependent additive offset in $D$ of order $c|\log\epsilon|$. The residual $D\simeq7.7$ after $t_R$ is subleading. We locate both times by crossings of surface costs, not by setting the full $D$ to zero.

\paragraph{A separately written solver.}
For the vacuum $f=0.1$ history we solved the same two null equations with a separate code. Each piece of the background is written in closed form, $\psi=f'^{-1/2}=aI_0+bK_0$ in Bessel functions of an argument proportional to $e^{-\gamma u/2}$, matched across the shock, and the tail integrals follow from the Wronskian. All quantities are evaluated at 40 digits; gradients and Hessians use fixed-step central differences. Stationary points are found by a scan in $Y$ followed by a two-dimensional Newton iteration in $(Y,X^-)$; the kink of the generalized entropy at the shock is detected and excluded, and it never gives the minimum (margin at least $538$). At all nine window ends of the original scan the two codes agree to $2\times10^{-7}$ in every entropy and surface position, the gradient residuals are below $10^{-24}$, and every selected surface is a saddle in $(Y,X^-)$. Bisection with this code gives the first row of the table.

\paragraph{Finite width.}
Replacing the sharp shock by a logistic ramp of the incoming energy of width $w$ (in units $2\pi T_1=1$) gives a peak departure $734.5$ and ratio $3.09$ for $w=1$, and $729.1$ and $3.12$ for $w=3$. The frozen shared surface moves to $13.7$ and $22.3$ before the center of the ramp. A width of a few thermal times thus changes the ratio by up to $1\%$ and the peak by up to $0.8\%$.

\paragraph{RST pulses.}
In the RST functional of Sec.~\ref{sec:rst}, with $M=2000$ and $b_1=3$, we add to the incoming energy flux a logistic pulse of width $0.3$ centred at $s_p$ whose integral raises $S_{\rm BH}$ by $P$. We take $u_2=3200$ and $s_p=3800$ for $P=150$, and $u_2=3000$ and $s_p=4200$ for $P=400$, both after the Page time $4M/3$, and leave the incoming state, $W(s)=s$, unchanged. The pulse enters the dilaton terms linearly; the stationarity condition in $s$ keeps its form because the pulse contributions to $\Omega'$ cancel. Since $T$ is fixed, $\varepsilon=-1/4$ and $s_{\rm out}=1/2$ exactly, so the leading order gives $t_{P'}-s_p=4P/3$, $t_R-s_p=4P$ and a ratio of exactly $3$ for any $P$. The full functional gives $t_{P'}-s_p=190.4$ and $t_R-s_p=584.9$ (ratio $3.07$) for $P=150$, and $521.5$ and $1582.2$ (ratio $3.03$) for $P=400$; the excess over $3$ shrinks as the pulse grows, as expected for offsets of order a scrambling time. Letter Fig.~\ref{fig:diary}(b) tests $D$, which remains defined across the change of partition. For $P=400$ the split partition wins at $u_1-s_p=1400$ and $1700$, where $0<\widetilde I<2K$. The $AC$ wedge is still connected, but $\GMc=\widetilde I/2$ rather than $s_3+\Dq$.

\section{Numerical accuracy and independent checks}\label{sec:numerics}
The JT checks use closed Bessel backgrounds, stable ODE evolution of $\mathcal L_f$, $\log f'$ and $(f_\infty-f)/f'$, and independent high-precision reconstruction.
The ODE implementation uses DOP853 with relative tolerance $2\times10^{-12}$.
Tightening it to $8\times10^{-14}$ changes $\Dq$ by at most
$1.3\times10^{-6}$ in the recorded checks. Because large entropy terms cancel,
we check the final entropy difference separately.

At the sensitive scaling point $\kappa_1=3\times10^{-5}$,
$T_b/T_1=0.9$, a 70-digit evaluation gives
$\Dq=0.141739917885$ and $\Dq/\Pprod=0.9965199420$.
The double-precision values differ by $1.07\times10^{-6}$ in the
excess and $7.49\times10^{-6}$ in the ratio. The scaling protocol fixes
$c=12$, $2\pi T_1=1$, $S_0=0$, $b_1=1$, $\gamma t=1$ and $L=2/\sqrt{\kappa_1}$. Constant hot baths use the same exact equations.

\paragraph{Scope of the checks.}
Constant-bath configurations are also computed by an independent Bessel-function implementation. 

\section{The tripartite signal inequality}\label{sec:signal}
For pure states on $ABC$ with time-symmetric holographic duals, Ref.~\cite{BKCMR2026} proved
\begin{equation}
 \tfrac12h(X{:}Y)\ge\GMc
 \label{eq:signal}
\end{equation}
for each pair, with $h=S_R-I$ the Markov gap. We write $M_Z$ for the margin, the left side minus the right, labelled by the third party $Z$. For a pure state
\begin{equation}
 M_Z=\tfrac12S_R(X{:}Y)+S_Z-S^{(3)},
 \label{eq:margin}
\end{equation}
where $S^{(3)}=\min\{S_{\rm sh}^{(3)},S_{\rm sp}^{(3)}\}$ in our calculation. Substituting Eq.~\eqref{eq:candidates} gives
\begin{equation}
 \begin{split}
 M_Z={}&\tfrac12 S_R(X{:}Y)+S_Z-g_1-g_2\\
 &+\max\{0,\tfrac12\widetilde I-K\}.
 \end{split}
\end{equation}
The last term is the reduction in multi-entropy when the shared partition wins. Since Lorentzian stationarity alone does not establish the inequality, we evaluate the three margins directly.

\paragraph{Leading order.}
At $O(1/G)$ and $O(c)$, with large-$c$ matter and the two cross-sections that the island rule gives for each $B$-pair (at the bath junction, or at the island endpoint $Q_1$ or $Q_2$), the margins in the three phases of Letter Eq.~(\ref{eq:phases}) are
\begin{center}
\begin{tabular}{cccc}
\toprule
phase & $M_B$ ($A{:}C$) & $M_C$ ($A{:}B$) & $M_A$ ($B{:}C$)\\
\midrule
shared, $\widetilde I>2K$ & $\delta_{\rm J}$ & $\delta_{\rm J}+e_2$ & $\delta_{\rm J}+e_1$\\
split, $0<\widetilde I<2K$ & $\delta_{\rm J}+K-\tfrac12\widetilde I$ & $0$ & $0$\\
split, $\widetilde I<0$ & $0$ & $0$ & $0$\\
\bottomrule
\end{tabular}
\end{center}
Here
\begin{equation}
 e_i=\tfrac12[G_1(Q_i)+G_2(Q_i)-g_3]
\end{equation}
is the excess of the shared functional at the ordinary QES $Q_i$ over its value at $Q_3$. The shared-phase entries assume the cross-section at the bath junction; with the cross-section at the island endpoint the entry is $\tfrac12(\widetilde I-2K)>0$ instead. In the $B$-island phase the $AC$ wedge is disconnected and we drop the $O(G^0)$ matter reflected entropy. Four points follow.

(i) The $A{:}C$ entry is Letter Eq.~(\ref{eq:GM}). Its constant margin $\delta_{\rm J}=(c/12)\log(27/16)$ is also the margin that Ref.~\cite{BKCMR2026} finds for three adjacent intervals in the vacuum.

(ii) In the split phase with $\widetilde I>0$, the $A{:}B$ cross-section ends at $Q_1$ and the $B{:}C$ cross-section at $Q_2$. Together with the ordinary QES of the remaining party, each gives the same pair of split endpoints. Hence
\begin{equation}
 \tfrac12h(A{:}B)=\tfrac12h(B{:}C)=\tfrac12I(A{:}C)=\GMc,
\end{equation}
so both bounds in Eq.~\eqref{eq:signal} are saturated.

(iii) The multipartite transition is therefore where the $B$-pair bounds become saturated, with $\GMc=\tfrac12I(A{:}C)$ extensive. In the vacuum examples of Ref.~\cite{BKCMR2026} the margin stays at $\delta_{\rm J}$; here, once $B$ has a multipartite island, the bound leaves no room for a larger $\GMc$ at the given Markov gaps. In the $B$-island phase all three margins vanish at this order, and their sign is set by $O(G^0)$ and non-replica-symmetric corrections, which we do not compute.

(iv) In the shared phase with both $B$-pair cross-sections at the bath junctions, $2\Dq=g_3-g_1-g_2$ gives $2e_1=G_2(Q_1)-g_2-2\Dq$ and $2e_2=G_1(Q_2)-g_1-2\Dq$, so
\begin{equation}
 \begin{split}
 &\min\{G_2(Q_1)-g_2,\,G_1(Q_2)-g_1\}-2\Dq\\
 &\quad=2\bigl[\min\{M_A,M_C\}-\delta_{\rm J}\bigr]
 \end{split}
\end{equation}
exactly. With the ordinary QESs on their endpoint branches, the two entries are $F(u_1)$ and $F(u_2)$ at leading order. Only then do we identify the left side with the Letter's $h_{\rm rand}-2\Dq$ at that order. Letter Eq.~(\ref{eq:bound}) thus states that both $B$-pair margins are at least $\delta_{\rm J}$ at this order, while Eq.~\eqref{eq:signal} needs only that they be nonnegative. The history dependence of the Markov gap appears here as history-dependent slack in the $B$-pair bounds.

\paragraph{Numerical checks.}
We evaluated all three margins with the full JT entropies on the vacuum growing-window scans at $\kappa_1=10^{-3}$ and $10^{-4}$ ($\gamma L\le3$), constant baths at $\kappa_1=10^{-3}$ with $T_b/T_1=0.1$, $0.15$, $0.5$ and $2$ ($\gamma L\le6$). No margin is negative. The margins agree with the table above to rounding, and the identity of point (iv) holds to $2\times10^{-14}$ relative to $S^{(3)}$.

In the shared phase the $B$-pair margins never fall below $\delta_{\rm J}$. The excess $e_1$ is smallest, $4.5\times10^{-6}$, for the hot bath $T_b/T_1=2$, where $Q_1$ approaches $Q_3$. Since $Q_3$ is a Lorentzian extremum, the Hessian of $G_1+G_2$ there is indefinite; at $T_b/T_1=2$ its eigenvalues in $(Y,\zeta)$ are about $-1\times10^{8}$ and $+10$. The displacement $Q_1-Q_3$ lies almost entirely along the positive direction, so $e_1$ is positive and quadratic. The QESs of $A$, $C$ and the shared surface lie at nearly the same $\zeta$; this alignment, not a theorem, protects the inequality in our examples. A violation would need $e_1<-\delta_{\rm J}$, which requires $Q_1$ to be displaced from $Q_3$ along the negative direction. None of our histories does this.

\end{document}